\documentclass[11pt,a4paper]{article}
\usepackage[margin=24mm]{geometry}
\usepackage{amsmath,amssymb,amsthm,mathrsfs,booktabs,graphicx,tikz-cd,cite}
\usepackage[hidelinks]{hyperref}
\numberwithin{equation}{section}
\newtheorem{theorem}{Theorem}[section]
\newtheorem{lemma}[theorem]{Lemma}
\newtheorem{corollary}[theorem]{Corollary}
\newtheorem{proposition}[theorem]{Proposition}
\theoremstyle{definition}
\newtheorem{definition}[theorem]{Definition}
\newtheorem{remark}[theorem]{Remark}
\newtheorem{hypothesis}{Hypothesis}
\newenvironment{prof}[1][Proof]{\begin{proof}[#1]}{\end{proof}}
\allowdisplaybreaks[4]
\begin{document}
\begin{center}
\begingroup
\renewcommand{\thefootnote}{}
{\LARGE\bfseries High-order Analysis of Semantic Variables\\[4pt]
in Semantic Communication\footnotemark\par}
\footnotetext{This work was supported by the National Key R\&D Program of China
(Grant Nos. 2025YFF0514400 and 2025YFF0514404) and the National Natural Science Foundation of China
(Grant No. 62293481).}
\endgroup
\setcounter{footnote}{0}
\vspace{1.3em}
{\large Yifei She$^1$, Jiatong Wu$^2$, Zijian Liang$^3$, Kai Niu$^{1,*}$, Ping Zhang$^2$\par}
\medskip
\small
$^1$Key Laboratory of Universal Wireless Communications, Ministry of Education,\\
Beijing University of Posts and Telecommunications, Beijing 100876, China\\
\texttt{sheyifei@bupt.edu.cn, niukai@bupt.edu.cn}\\[5pt]
$^2$State Key Laboratory of Networking and Switching Technology,\\
Beijing University of Posts and Telecommunications, Beijing 100876, China\\
\texttt{wujt@bupt.edu.cn, pzhang@bupt.edu.cn}\\[5pt]
$^3$Department of Control Science and Engineering, Tongji University, Shanghai, China\\
\texttt{zjliang@tongji.edu.cn}\\[5pt]
$^*$Corresponding author
\end{center}
\begin{abstract}
Semantic communication concerns the representation and transmission of meaning beyond the exact reproduction of syntactic symbols, motivating a formal characterization of semantic variables. We formulate synonymity as an equivalence relation on the syntactic space and define synonymous mappings, synonymous sets, and semantic variables through the induced quotient maps and quotient spaces. We then develop a higher-order analysis of semantic variables in two complementary directions. For depth extension, we construct higher-order semantic variables through successive quotient maps, establish a non-increasing semantic entropy chain, and extend the semantic information bottleneck. For breadth extension, a Lipschitz pointwise evaluation function yields stability bounds within synonymous sets, and covering and packing numbers give an upper bound on the number of regular synonymous sets that remain distinguishable at a prescribed resolution. Finally, we extend the semantic variables to continuous syntactic spaces, approximate semantic entropy using differential entropy and synonymous-set volumes, and derive a quadratic approximation-error bound.
\end{abstract}
\section{Introduction}
In classical information theory, Shannon formulated the basic problem of communication as the exact or approximate reproduction of a message selected from a set of possible messages. Under this technical formulation, classical information theory concerns the statistical uncertainty of possible messages, coding constraints, and transmission mechanisms, while the semantic aspects of messages are not treated as core mathematical objects \cite{Shannon1948}. Weaver subsequently distinguished three levels of communication: technical, semantic, and effectiveness \cite{5499cb8d-be4a-3eed-b57d-58d5a4a1ef5c}. This distinction separates the semantic problem from the technical transmission problem addressed by classical information theory and leads to a novel mathematical question: which syntactic symbols may be treated as semantically equivalent?

Recent advances in semantic communication have provided operational answers, through end-to-end learning and task-oriented transceiver design, to the question of when different syntactic symbols may be regarded as semantically equivalent.
Rather than constructing an explicit equivalence relation in advance, these systems encode the criterion for semantic equivalence in their training objectives and task-dependent performance measures. Textual and speech-based semantic communication systems assess communication quality through sentence-level semantic recovery, speech recognition accuracy, or speech synthesis quality \cite{9398576,10038754,11432924}, whereas task-oriented systems directly optimize downstream performance in image retrieval, machine translation, visual question answering, and edge inference \cite{9830752,9606667,11173867}. With semantic recovery or task performance as the system objective, input representations may be treated as operationally equivalent when their differences have negligible effects on the objective, allowing irrelevant components to be discarded or down-weighted \cite{10159023,10110357,10466397}.
Together, these works show that semantic representations have become learnable, transmissible, and optimizable design objects in communication systems \cite{9955525, 11506355}. Their success, however, primarily concerns how to obtain semantic representations under a given training dataset, model architecture, and task loss. Such representations are typically determined implicitly through the training process, rather than explicitly formulated as mathematical objects independent of particular algorithms and system implementations. Therefore, further mathematical study of semantic representations is needed.

In parallel with these engineering developments, semantic information has been studied through several theoretical approaches. Early work investigated semantic information through logical probability and propositional content \cite{carnap1952outline}. Subsequent studies formulated semantic problems through rate-distortion between intrinsic states and extrinsic observations, or characterized them using end-to-end distortion and semantic distortion-cost regions \cite{9518240,10.1109/TMC.2024.3406375}. The most direct conceptual basis for our paper is the synonymity-based semantic information theory proposed by Niu and Zhang \cite{11155147,niu2025mathematical,11454444}. In this framework, synonymity means that multiple syntactic symbols may be treated equivalently and are therefore grouped into a synonymous set. By aggregating their probabilities, the framework induces a probability distribution on semantic variables, to which classical information measures are applied to define semantic entropy, semantic mutual information, and related quantities. 

In the AI-native network architecture envisioned for 6G, semantic communication increasingly relies on neural networks to extract and encode task-relevant representations \cite{10855638}. Across network layers, lower-order representations are progressively aggregated into more abstract semantic representations, providing an operational interpretation of depth extension. At any fixed semantic level, syntactic representations assigned to the same semantic symbol should behave consistently under the task evaluation, while distinct semantic symbols should remain distinguishable in the underlying metric structure, motivating breadth extension. Semantic variables and their hierarchical and geometric structures have not yet been characterized. Therefore, we formulate synonymity as an equivalence relation, define semantic variables through the induced quotient maps and quotient spaces, and conduct a higher-order analysis of semantic variables along two complementary directions: depth extension and breadth extension.

For depth extension, we construct higher-order semantic variables through successive quotient maps and establish a non-increasing chain of semantic entropies. The total entropy reduction admits an exact decomposition into conditional entropies over adjacent layers, identifying the intra-fiber uncertainty removed at each step of depth extension. We further extend the semantic information bottleneck and formulate a local merge criterion that characterizes the trade-off between semantic entropy reduction and the loss of task-relevant information.

For breadth extension, we characterize regular synonymous sets by evaluation stability and $r$-chain connectedness, and use the Lipschitz condition and internal covering numbers to control the intra-fiber evaluation range. At a prescribed resolution, covering and packing numbers yield an upper bound on the number of regular synonymous sets that remain distinguishable, revealing how internal covering complexity and inter-set separation constrain the number of distinguishable semantic symbols supported by the syntactic space.

Following these two perspectives, Section~\ref{sec:2} formulates semantic variables through quotient maps and introduces the preliminary probabilistic and metric structures. Sections~\ref{sec:3} and~\ref{sec:4} develop depth extension and breadth extension, respectively. Section~\ref{sec:5} extends the quotient formulation from discrete to continuous syntactic spaces.

\section{Preliminaries}
\label{sec:2}

\subsection{Semantic Variables Induced by Quotient Maps}
\label{subsec:2.1}

We work on a probability space $(\Omega,\mathcal F,\mathbb P)$ and first consider finite-valued syntactic variables.

\begin{definition}
\label{definition:2.1}
Let $\mathcal U$ be a nonempty finite set equipped with the $\sigma$-algebra $2^{\mathcal U}$. The measurable space $(\mathcal U,2^{\mathcal U})$ is called a syntactic space, and its elements are called syntactic symbols. A syntactic variable is a random element taking values in $\mathcal U$, namely, a measurable map
\begin{equation}
U:(\Omega,\mathcal F)\to(\mathcal U,2^{\mathcal U}).
\end{equation}
For every $u\in\mathcal U$, its probability is inherited from the underlying probability space through its inverse image:
\begin{equation*}
\mathbb P(U=u)=\mathbb P\bigl(U^{-1}(\{u\})\bigr).
\end{equation*}
\end{definition}

\begin{definition}
\label{definition:2.2}
Let $\sim_0$ be an equivalence relation on $\mathcal U$. This equivalence relation specifies which syntactic symbols are regarded as semantically indistinguishable at the first-order semantic level. For $u\in\mathcal U$, denote its equivalence class by
\begin{equation*}
[u]:=\{v\in\mathcal U:v\sim_0 u\}.
\end{equation*}
The first-order semantic space is the quotient space
\begin{equation}
\tilde{\mathcal U}^{(1)}:=\mathcal U/\sim_0=\{[u]:u\in\mathcal U\}.
\end{equation}
Since $\mathcal U$ is finite, $\tilde{\mathcal U}^{(1)}$ is also finite and is naturally equipped with the $\sigma$-algebra $2^{\tilde{\mathcal U}^{(1)}}$. Hence $\left(\tilde{\mathcal U}^{(1)},2^{\tilde{\mathcal U}^{(1)}}\right)$ is a finite measurable space. Its elements are called first-order semantic symbols and are denoted by $\tilde u^{(1)}\in\tilde{\mathcal U}^{(1)}$.

The quotient map associated with $\sim_0$ is
\begin{equation*}
q_0:\mathcal U\to\tilde{\mathcal U}^{(1)},\qquad q_0(u):=[u].
\end{equation*}

When no ambiguity can arise, we suppress first-order superscripts and write
\begin{equation*}
\tilde{\mathcal U}:=\tilde{\mathcal U}^{(1)},\qquad \tilde u:=\tilde u^{(1)},\qquad q:=q_0:\mathcal U\to\tilde{\mathcal U}.
\end{equation*}
\end{definition}

\begin{definition}
\label{definition:2.3}
The first-order synonymous mapping is defined by $f^{(1)}:\tilde{\mathcal U}^{(1)}\to 2^{\mathcal U}$, where
\begin{equation}
f^{(1)}(\tilde u^{(1)}):=q_0^{-1}\bigl(\{\tilde u^{(1)}\}\bigr)=\{u\in\mathcal U:q_0(u)=\tilde u^{(1)}\}.
\end{equation}
In the first-order-only notation, this becomes
\begin{equation*}
f:\tilde{\mathcal U}\to 2^{\mathcal U},\qquad f(\tilde u):=q^{-1}(\{\tilde u\}).
\end{equation*}
\end{definition}

\begin{remark}
\label{remark:2.4}
Although quotient elements are equivalence classes by definition, we distinguish a semantic symbol from its fiber. The symbol $\tilde u\in\tilde{\mathcal U}$ is treated as a point of the quotient semantic space, whereas $ f(\tilde u)=q^{-1}(\{\tilde u\})\subseteq\mathcal U $ is its set-valued representation in the syntactic space. Thus $q$ maps syntactic symbols to quotient-level symbols, while $f$ assigns each quotient-level symbol to its fiber of syntactic representatives.
\end{remark}

\begin{definition}
\label{definition:2.5}
The first-order semantic variable is defined by
\begin{equation}
\tilde U^{(1)}:=q_0\circ U.
\end{equation}
Equivalently,
\begin{equation*}
\tilde U^{(1)}:(\Omega,\mathcal F)\to
\bigl(\tilde{\mathcal U}^{(1)},2^{\tilde{\mathcal U}^{(1)}}\bigr).
\end{equation*}
Since
\begin{equation*}
\tilde{\mathcal U}^{(1)}
=\mathcal U/\sim_0
=\{[u]:u\in\mathcal U\}
\subseteq 2^{\mathcal U},
\end{equation*}
each first-order semantic symbol is an equivalence class in $\mathcal U$, and hence a subset of $\mathcal U$. Therefore, for every $\omega\in\Omega$,
\begin{equation*}
\tilde U^{(1)}(\omega)=q_0(U(\omega))=[U(\omega)]\subseteq\mathcal U.
\end{equation*}
Thus, viewed as a set-valued map into $2^{\mathcal U}$, $\tilde U^{(1)}$ is a random set in the sense of \cite{Molchanov2017}. More precisely, equipping the finite space $\mathcal U$ with the discrete topology, every subset of $\mathcal U$ is closed and compact, and for every $K\subseteq\mathcal U$,
\begin{equation*}
\begin{aligned}
\{\omega:\tilde U^{(1)}(\omega)\cap K\ne\emptyset\}
&= \{\omega:[U(\omega)]\cap K\ne\emptyset\} =\{\omega:\exists k\in K,\ U(\omega)\in q_0^{-1}(\{q_0(k)\})\}  \\
&=\bigcup_{k\in K}\ \bigcup_{u\in q_0^{-1}(\{q_0(k)\})}
\{\omega:U(\omega)=u\}\in\mathcal F .
\end{aligned}
\end{equation*}
This event is measurable because it is a finite union of events of the form $\{\omega:U(\omega)=u\}$. Hence $\tilde U^{(1)}$ is a random closed set in the finite discrete sense. In the first-order-only notation, we write $\tilde U:=\tilde U^{(1)}=q\circ U$.
\end{definition}

\begin{lemma}
\label{lemma:2.6}
Let $\tilde U=q\circ U$ be regarded as a random set, with $\tilde{\mathcal U}=\mathcal U/\sim=\{[u]:u\in\mathcal U\}\subseteq 2^{\mathcal U}$. We consider only valid test sets $K\subseteq\mathcal U$, namely quotient-induced equivalence classes, since only these subsets represent semantic symbols. The capacity functional of $\tilde{U}$ is defined by $T_{\tilde{U}}(K) := \mathbb{P}(\tilde{U} \cap K \neq \varnothing)$.
Then
\begin{equation}
T_{\tilde U}(K)=\mathbb P(U\in K)=\sum_{u\in K}\mathbb P(U=u).
\end{equation}
\end{lemma}

\begin{prof}
\label{prof:2.6}
The quotient space $\tilde{\mathcal U}$ is a partition of $\mathcal U$, and $\tilde U(\omega)=[U(\omega)]$ is the unique equivalence class containing $U(\omega)$. Hence, for every $K\in\tilde{\mathcal U}$ and every $\omega\in\Omega$,
\begin{equation*}
\tilde U(\omega)\cap K\ne\emptyset
\quad\Longleftrightarrow\quad
\tilde U(\omega)=K
\quad\Longleftrightarrow\quad
U(\omega)\in K.
\end{equation*}
Consequently,
\begin{equation*}
\{\omega:\tilde U(\omega)\cap K\ne\emptyset\}
=
\{\omega:U(\omega)\in K\}.
\end{equation*}
Taking probabilities and using the finiteness of $\mathcal U$ yield
\begin{equation*}
T_{\tilde U}(K)=\mathbb P(U\in K)=\sum_{u\in K}\mathbb P(U=u),
\end{equation*}
as claimed.
\end{prof}

\begin{remark}
\label{remark:2.7}
Higher-order semantic variables are defined in Section~\ref{sec:3}. In Proposition~\ref{proposition:3.6}, we show that any finite layer-by-layer quotient construction is equivalent to a first-order quotient construction.
\end{remark}

Consequently, semantic variables are not introduced independently of syntactic variables. They are induced by quotient maps on finite measurable spaces. Each semantic space is a quotient of the preceding space, each semantic symbol is a point in the corresponding quotient space, and each synonymous mapping maps a quotient-level symbol back to its fiber in the lower-level space. Probability is always assigned by inverse images in the underlying sample space, which keeps syntactic symbols, semantic symbols, synonymous sets, and probability measures mutually consistent.

\subsection{Semantic Information Measures and Metric Geometry}
\label{subsec:2.2}

Recall from Subsection~\ref{subsec:2.1} that the quotient construction gives
\begin{equation*}
\tilde U=q\circ U,\qquad q:\mathcal U\to\tilde{\mathcal U},\qquad f:\tilde{\mathcal U}\to 2^{\mathcal U},\qquad f(\tilde u):=q^{-1}(\{\tilde u\}).
\end{equation*}
This subsection introduces two classes of quantities associated with this construction: semantic information measures for $\tilde U$, and metric-geometric measures for the synonymous sets $f(\tilde u)$. By Proposition~\ref{proposition:3.6}, any finite layer-by-layer quotient construction is equivalent to a first-order semantic variable. Therefore, first-order superscripts are omitted by default.

\begin{definition}
\label{definition:2.8}
For any semantic symbol $\tilde u\in\tilde{\mathcal U}$ with $\mathbb P(\tilde U=\tilde u)>0$, its semantic self-information is defined by
\begin{equation}
I_s(\tilde u):=-\log \mathbb P(\tilde U=\tilde u)=-\log\left(\sum_{u\in f(\tilde u)}\mathbb P(U=u)\right).
\end{equation}
Here and throughout this subsection, $\log$ denotes logarithm to base $2$.
\end{definition}

\begin{definition}
\label{definition:2.9}
The semantic entropy of the semantic variable $\tilde U$ is the Shannon entropy computed on the quotient-induced semantic distribution:
\begin{equation}
H_s(\tilde U):=\mathbb E[I_s(\tilde U)]=-\sum_{\tilde u\in\tilde{\mathcal U}}\mathbb P(\tilde U=\tilde u)\log \mathbb P(\tilde U=\tilde u),
\end{equation}
with the convention $0\log 0:=0$.
\end{definition}

\begin{definition}
\label{definition:2.10}
Let $\tilde U$ and $\tilde V$ be two semantic variables induced by quotient maps from syntactic variables $U$ and $V$, respectively. Their full semantic mutual information is defined as the Shannon mutual information of the quotient-induced joint distribution:
\begin{equation}
\tilde I_s(\tilde U;\tilde V):=\sum_{\tilde u\in\tilde{\mathcal U}}\sum_{\tilde v\in\tilde{\mathcal V}}\mathbb P(\tilde U=\tilde u,\tilde V=\tilde v)\log\frac{\mathbb P(\tilde U=\tilde u,\tilde V=\tilde v)}{\mathbb P(\tilde U=\tilde u)\mathbb P(\tilde V=\tilde v)}.
\end{equation}
Equivalently,
\begin{equation*}
\tilde I_s(\tilde U;\tilde V)=H_s(\tilde U)+H_s(\tilde V)-H_s(\tilde U,\tilde V),
\end{equation*}
where $H_s(\tilde U,\tilde V)$ denotes the Shannon entropy of the joint semantic variable $(\tilde U,\tilde V)$.
\end{definition}

The semantic information measures introduced above depend only on the probability distribution induced by the quotient map. To study the distinguishability structure among synonymous sets, we further equip the syntactic space with a metric.

\begin{definition}
\label{definition:2.11}
Let
\begin{equation*}
d_{\mathcal U}:\mathcal U\times\mathcal U\to[0,\infty)
\end{equation*}
be a metric on $\mathcal U$. Then $(\mathcal U,d_{\mathcal U})$ is a finite metric space. For $u,v\in\mathcal U$, the value $d_{\mathcal U}(u,v)$ describes the distance between the syntactic symbols $u$ and $v$ in the syntactic space.
\end{definition}

\begin{remark}
\label{remark:2.12}
The metric $d_{\mathcal U}$ encodes syntactic distinguishability, not semantic similarity. This follows the information-theoretic separation between the transmission of symbols and their semantic interpretation \cite{Shannon1948}: semantic equivalence is determined by the quotient map $q$, or equivalently by the equivalence relation $\sim_0$, rather than by the metric $d_{\mathcal U}$.
\end{remark}

\begin{hypothesis}
Let $\delta_{\mathrm{disc}}>0$ be a given engineering discrimination threshold determined by the communication or observation system. The syntactic space is required to satisfy
\begin{equation}
\min_{\substack{u,v\in\mathcal U\\u\ne v}}d_{\mathcal U}(u,v)\ge\delta_{\mathrm{disc}}.
\end{equation}
\end{hypothesis}

This hypothesis requires distinct syntactic symbols to be discriminable at the given engineering resolution, not merely different as points in a finite metric space. If it fails, the syntactic symbols should be redesigned before any semantic communication problem is considered.

\begin{definition}
\label{definition:2.13}
For any $u\in\mathcal U$ and $r\ge 0$, define the closed syntactic ball centered at $u$ with radius $r$ by
\begin{equation*}
B_{\mathcal U}(u,r):=\{v\in\mathcal U:d_{\mathcal U}(u,v)\le r\}.
\end{equation*}
For any nonempty set $A\subseteq\mathcal U$, its internal covering number at scale $r$ is defined by
\begin{equation}
N_{\mathcal U}(A,r):=\min\left\{m\in\mathbb N:A\subseteq\bigcup_{i=1}^{m}B_{\mathcal U}(c_i,r),\ c_i\in A\right\}.
\end{equation}
Since $A$ is nonempty and finite, the above minimum always exists. Applying this definition to the synonymous set associated with a semantic symbol, we define the internal covering number of $\tilde u$ at scale $r$ by
\begin{equation}
N_s(\tilde u,r):=N_{\mathcal U}(f(\tilde u),r).
\end{equation}
\end{definition}
Intuitively, $N_s(\tilde u,r)$ measures how many syntactic balls of radius $r$ are needed to cover $f(\tilde u)$, and hence how compact this synonymous set is at scale $r$. This scale is geometric rather than pointwise: unlike the discrimination threshold $\delta_{\mathrm{disc}}$, which fixes syntactic resolvability, $r$ is used to describe the coarse structure of synonymous sets and is typically taken with $r\ge\delta_{\mathrm{disc}}$. For instance, two RGB images differing in one pixel value may be distinguishable at the syntactic scale $\delta_{\mathrm{disc}}$, while still being indistinguishable at a coarser semantic scale $r$.

\begin{definition}
\label{definition:2.14}
Once the syntactic metric is fixed, for any nonempty set $B\subseteq\mathcal U$ and any $u\in\mathcal U$, define the distance from $u$ to $B$ by
\begin{equation*}
d_{\mathcal U}(u,B):=\inf_{v\in B}d_{\mathcal U}(u,v).
\end{equation*}
For any nonempty sets $A,B\subseteq\mathcal U$, their Hausdorff distance is defined by
\begin{equation*}
d_{\mathrm H}(A,B):=\sup\left\{\sup_{a\in A}d_{\mathcal U}(a,B),\sup_{b\in B}d_{\mathcal U}(b,A)\right\}.
\end{equation*}
Since each semantic symbol $\tilde u\in\tilde{\mathcal U}$ corresponds to a nonempty synonymous set $f(\tilde u)\subseteq\mathcal U$, the same Hausdorff-distance notation can be used for semantic symbols by applying it to their synonymous sets. For any $\tilde u,\tilde v\in\tilde{\mathcal U}$, define
\begin{equation}
d_{\mathrm H}(\tilde u,\tilde v):=d_{\mathrm H}\left(f(\tilde u),f(\tilde v)\right).
\end{equation}
\end{definition}
The notation $d_{\mathrm H}(\tilde u,\tilde v)$ will be used throughout the paper when discussing the geometric distance between semantic symbols.

In summary, semantic self-information $I_s(\cdot)$ and semantic entropy $H_s(\cdot)$ describe the uncertainty of the quotient-induced semantic distribution and will be used to analyze semantic compression and entropy variation. The internal covering number and Hausdorff distance describe the geometry of synonymous sets in the syntactic space and will be used to analyze their distinguishability and compactness.

\subsection{Summary of Notation}

Table~\ref{tab:main_notation} summarizes the principal notation used in the subsequent analysis, while symbols specific to individual results are introduced locally.

\begin{table}
\centering
\small
\begin{tabular}{|p{0.28\textwidth}|p{0.62\textwidth}|}
\hline
\textbf{Notation} & \textbf{Meaning} \\
\hline
$U$, $\mathcal U$, $u$ & Syntactic variable, syntactic space, and syntactic symbol \\
\hline
$\sim_n$, $q_n$ & Equivalence relation on the $n$-th order space and its quotient map \\
\hline
$\tilde U^{(n)}$, $\tilde{\mathcal U}^{(n)}$, $\tilde u^{(n)}$ & $n$-th order semantic variable, semantic space, and semantic symbol \\
\hline
$f^{(n)}(\tilde u^{(n)})$ & Fiber of an $n$-th order semantic symbol in the preceding semantic space \\
\hline
$I_s(\tilde u)$, $H_s(\tilde U)$, $\tilde I_s(\tilde U;\tilde V)$ & Semantic self-information, semantic entropy, and full semantic mutual information \\
\hline
$d_{\mathcal U}$, $B_{\mathcal U}(u,r)$ & Syntactic metric and closed ball of radius $r$ centered at $u$ \\
\hline
$N_s(\tilde u,r)$ & Internal covering number of the synonymous set $f(\tilde u)$ at scale $r$ \\
\hline
$d_{\mathrm H}(A,B)$, $\operatorname{diam}(A)$ & Hausdorff distance and set diameter \\
\hline
$\mathcal T$, $\tilde{\mathcal T}$, $\Delta\tilde{\mathcal T}(A)$ & Pointwise evaluation, set-level evaluation, and evaluation range of $A$ \\
\hline
$\mathcal P_{\mathcal U}(X,r/2)$ & Packing number of $X$ at radius $r/2$ \\
\hline
\end{tabular}
\caption{Main notation used throughout the paper\label{tab:main_notation}}
\end{table}

\section{Depth Extension of Semantic Variables}
\label{sec:3}
In semantic communication, encoders are commonly implemented by multilayer neural networks that map inputs layer by layer into increasingly abstract representation spaces and merge details that need no longer be distinguished at higher semantic levels \cite{liang2025synonymous}. This layerwise encoding process can be idealized in terms of successive quotient maps. Depth extension characterizes the higher-order semantic variables induced by this layerwise aggregation and the associated changes in information. Conversely, a higher-order semantic symbol generally corresponds to multiple lower-order representations. The inverse correspondence of a quotient map is therefore set-valued, and the associated selection problem in decoding is beyond the scope of this paper.

For notational uniformity, we regard the syntactic space as the zeroth-order space and set $\tilde{\mathcal U}^{(0)}:=\mathcal U, \tilde U^{(0)}:=U$. The diagram below illustrates the resulting hierarchy of semantic spaces and the mappings between successive levels.

\begin{center}
\begin{tikzpicture}[
  x=1cm,
  y=1cm,
  >=stealth,
  scale=0.92,
  level-2 point/.style={
    circle,
    draw=black,
    fill=white,
    line width=0.45pt,
    inner sep=0pt,
    minimum size=3.2pt
  },
  level-3 point/.style={
    rectangle,
    fill=black,
    inner sep=0pt,
    minimum width=2.8pt,
    minimum height=2.8pt
  },
  level-4 point/.style={
    rectangle,
    draw=black,
    fill=white,
    line width=0.45pt,
    inner sep=0pt,
    minimum size=3.5pt,
    rotate=45
  }
]
\draw (0,0) ellipse [x radius=4.1,y radius=0.45];
\draw (0,1.55) ellipse [x radius=3.1,y radius=0.42];
\draw (0,2.95) ellipse [x radius=2.2,y radius=0.36];
\draw (0,4.15) ellipse [x radius=1.35,y radius=0.30];

\node[left] at (-4.35,0) {$\mathcal U$};
\node[left] at (-3.35,1.55) {$\tilde{\mathcal U}^{(1)}$};
\node[left] at (-2.45,2.95) {$\tilde{\mathcal U}^{(2)}$};
\node[left] at (-1.60,4.15) {$\tilde{\mathcal U}^{(N)}$};
\node[left] at (0.18,3.68) {$\vdots$};

\draw[->] (0.74,0.34) -- node[right, pos=0.42] {$q_0$} (1.26,1.4);
\draw[->] (-0.9,1.36) -- node[right] {$f_0$} (-0.73,0.2);
\draw[->] (1.01,1.74) -- node[right] {$q_1$} (0.54,2.97);
\draw[->] (-0.11,2.76) -- node[left, pos=0.46] {$f_1$} (-0.64,1.74);

\begin{scope}
\clip (0,0) ellipse [x radius=4.1,y radius=0.45];
\draw[dashed, rotate around={-16:(-3.495,-0.075)}] (-3.46,-0.06) ellipse [x radius=0.36,y radius=0.14];
\draw[dashed,rotate around={8:(-2.82,0.20)}] (-2.82,0.20) ellipse [x radius=0.19,y radius=0.15];
\draw[dashed,rotate around={-18:(-2.10,-0.145)}] (-2.10,-0.145) ellipse [x radius=0.40,y radius=0.14];
\draw[dashed,rotate around={-8:(-1.38,0.15)}] (-1.38,0.15) ellipse [x radius=0.19,y radius=0.15];
\draw[dashed,rotate around={36:(-0.675,0.055)}] (-0.675,0.055) ellipse [x radius=0.45,y radius=0.15];
\draw[dashed,rotate around={8:(0.05,-0.20)}] (0.05,-0.20) ellipse [x radius=0.19,y radius=0.15];
\draw[dashed,rotate around={20:(0.735,0.15)}] (0.735,0.15) ellipse [x radius=0.41,y radius=0.14];
\draw[dashed,rotate around={-8:(1.45,-0.16)}] (1.45,-0.16) ellipse [x radius=0.19,y radius=0.15];
\draw[dashed,rotate around={20:(2.16,0.115)}] (2.16,0.115) ellipse [x radius=0.40,y radius=0.14];
\draw[dashed,rotate around={17:(3.18,-0.08)}] (3.18,-0.08) ellipse [x radius=0.47,y radius=0.14];
\end{scope}

\foreach \x/\y in {
  -3.70/0.02,
  -3.29/-0.17,
  -2.82/0.20,
  -2.33/-0.07,
  -1.87/-0.22,
  -1.38/0.15,
  -0.92/-0.12,
  -0.43/0.23,
  0.05/-0.20,
  0.49/0.06,
  0.98/0.24,
  1.45/-0.16,
  1.93/0.03,
  2.39/0.20,
  2.86/-0.18,
  3.50/0.02}
  {\fill (\x,\y) circle (1.2pt);}

\begin{scope}
\clip (0,1.55) ellipse [x radius=3.1,y radius=0.42];
\draw[dashed,rotate around={-16:(-2.275,1.495)}] (-2.275,1.495) ellipse [x radius=0.34,y radius=0.14];
\draw[dashed,rotate around={8:(-1.48,1.61)}] (-1.48,1.61) ellipse [x radius=0.19,y radius=0.15];
\draw[dashed,rotate around={14:(-0.645,1.565)}] (-0.645,1.565) ellipse [x radius=0.47,y radius=0.14];
\draw[dashed,rotate around={-8:(0.08,1.47)}] (0.08,1.47) ellipse [x radius=0.19,y radius=0.15];
\draw[dashed,rotate around={-13:(1.005,1.515)}] (1.005,1.515) ellipse [x radius=0.44,y radius=0.14];
\draw[dashed,rotate around={8:(1.83,1.62)}] (1.83,1.62) ellipse [x radius=0.19,y radius=0.15];
\draw[dashed,rotate around={-8:(2.43,1.52)}] (2.43,1.52) ellipse [x radius=0.19,y radius=0.15];
\end{scope}

\foreach \x/\y in {
  -2.47/1.55,
  -2.08/1.44,
  -1.48/1.61,
  -0.95/1.49,
  -0.34/1.64,
  0.08/1.47,
  0.72/1.58,
  1.29/1.45,
  1.83/1.62,
  2.43/1.52}
  {\node[level-2 point] at (\x,\y) {};}

\begin{scope}
\clip (0,2.95) ellipse [x radius=2.2,y radius=0.36];
\draw[dashed,rotate around={-12:(-1.43,2.895)}] (-1.43,2.895) ellipse [x radius=0.42,y radius=0.15];
\draw[dashed,rotate around={-17:(-0.35,2.97)}] (-0.35,2.97) ellipse [x radius=0.44,y radius=0.15];
\draw[dashed,rotate around={-2:(1.05,2.96)}] (1.05,2.96) ellipse [x radius=0.78,y radius=0.20];
\end{scope}

\foreach \x/\y in {
  -1.68/2.95,
  -1.18/2.84,
  -0.62/3.05,
  -0.08/2.89,
  0.48/3.03,
  1.03/2.86,
  1.62/2.98}
  {\node[level-3 point] at (\x,\y) {};}

\foreach \x/\y in {
  -0.65/4.12,
  0.05/4.21,
  0.72/4.08}
  {\node[level-4 point] at (\x,\y) {};}

\end{tikzpicture}

\end{center}

\begin{definition}
\label{definition:3.1}
Let $N\ge 1$. Suppose that the $(N-1)$-th order semantic space
$\tilde{\mathcal U}^{(N-1)}$ and its $\sigma$-algebra
$2^{\tilde{\mathcal U}^{(N-1)}}$ have been constructed, together with the
$(N-1)$-th order semantic variable
\begin{equation*}
\tilde U^{(N-1)}:(\Omega,\mathcal F)\to
\left(\tilde{\mathcal U}^{(N-1)},2^{\tilde{\mathcal U}^{(N-1)}}\right).
\end{equation*}

Let $\sim_{N-1}$ be an equivalence relation on $\tilde{\mathcal U}^{(N-1)}$. For $\tilde u^{(N-1)}\in\tilde{\mathcal U}^{(N-1)}$, define
\begin{equation*}
[\tilde u^{(N-1)}]:=\left\{\tilde v^{(N-1)}\in\tilde{\mathcal U}^{(N-1)}:\tilde v^{(N-1)}\sim_{N-1}\tilde u^{(N-1)}\right\}.
\end{equation*}
The $N$-th order semantic space is the quotient space
\begin{equation}
\tilde{\mathcal U}^{(N)}
:=\tilde{\mathcal U}^{(N-1)}/\sim_{N-1}
=\{[\tilde u^{(N-1)}]:\tilde u^{(N-1)}\in\tilde{\mathcal U}^{(N-1)}\}
\subseteq 2^{\tilde{\mathcal U}^{(N-1)}}.
\end{equation}
It is equipped with the $\sigma$-algebra $2^{\tilde{\mathcal U}^{(N)}}$, so that $\left(\tilde{\mathcal U}^{(N)},2^{\tilde{\mathcal U}^{(N)}}\right)$ is again a finite measurable space. Its elements $\tilde u^{(N)}\in\tilde{\mathcal U}^{(N)}$ are called $N$-th order semantic symbols.

The quotient map at level $N-1$ is
\begin{equation*}
q_{N-1}:\tilde{\mathcal U}^{(N-1)}\to\tilde{\mathcal U}^{(N)},\qquad q_{N-1}(\tilde u^{(N-1)}):=[\tilde u^{(N-1)}].
\end{equation*}
\end{definition}

\begin{definition}
\label{definition:3.2}
The $N$-th order synonymous mapping is defined by $f^{(N)}:\tilde{\mathcal U}^{(N)}\to 2^{\tilde{\mathcal U}^{(N-1)}}$, where
\begin{equation*}
f^{(N)}(\tilde u^{(N)}):=q_{N-1}^{-1}\bigl(\{\tilde u^{(N)}\}\bigr)=\left\{\tilde u^{(N-1)}\in\tilde{\mathcal U}^{(N-1)}:q_{N-1}(\tilde u^{(N-1)})=\tilde u^{(N)}\right\}.
\end{equation*}
Thus, an $N$-th order semantic symbol is a point in the quotient space $\tilde{\mathcal U}^{(N)}$, while $f^{(N)}(\tilde u^{(N)})$ is its synonymous set in the lower-order semantic space $\tilde{\mathcal U}^{(N-1)}$.
\end{definition}

\begin{definition}
\label{definition:3.3}
The $N$-th order semantic variable is defined by
\begin{equation}
\tilde U^{(N)}:=q_{N-1}\circ \tilde U^{(N-1)}.
\end{equation}
Equivalently, $\tilde U^{(N)}:\Omega\to\tilde{\mathcal U}^{(N)}$.
Since $\tilde{\mathcal U}^{(N)}\subseteq 2^{\tilde{\mathcal U}^{(N-1)}}$, each $N$-th order semantic symbol is a subset of the lower-order semantic space. Therefore, for every $\omega\in\Omega$,
\begin{equation*}
\tilde U^{(N)}(\omega)
=q_{N-1}\bigl(\tilde U^{(N-1)}(\omega)\bigr)
=\bigl[\tilde U^{(N-1)}(\omega)\bigr]
\subseteq\tilde{\mathcal U}^{(N-1)}.
\end{equation*}
Viewed as a set-valued map into $2^{\tilde{\mathcal U}^{(N-1)}}$, $\tilde U^{(N)}$ is a random closed set on the finite discrete space $\tilde{\mathcal U}^{(N-1)}$. Indeed, for every $K\subseteq\tilde{\mathcal U}^{(N-1)}$,
\begin{equation*}
\{\omega:\tilde U^{(N)}(\omega)\cap K\neq\emptyset\}
\in\mathcal F,
\end{equation*}
because it is a finite union of events of the form $\{\omega:\tilde U^{(N-1)}(\omega)=\tilde u^{(N-1)}\}$. Thus the hit-or-miss event is measurable.
\end{definition}

\begin{proposition}
\label{proposition:3.4}
For $N\ge 1$, define the syntactic fiber $\Phi(\tilde u^{(N)})\subseteq\mathcal U$ by the set-valued composition
\begin{equation*}
\Phi:=f^{(1)}\circ f^{(2)}\circ\cdots\circ f^{(N)},
\end{equation*}
where the composition of set-valued maps is understood by taking unions over intermediate fibers. Equivalently,
\begin{equation*}
\Phi(\tilde u^{(N)})
=\bigcup_{\tilde u^{(N-1)}\in f^{(N)}(\tilde u^{(N)})}
\cdots
\bigcup_{\tilde u^{(1)}\in f^{(2)}(\tilde u^{(2)})}
f^{(1)}(\tilde u^{(1)})
\end{equation*}
in expanded form. Then, for any $N$-th order semantic symbol $\tilde u^{(N)}\in\tilde{\mathcal U}^{(N)}$,
\begin{equation*}
\mathbb P(\tilde U^{(N)}=\tilde u^{(N)})
=T_{\tilde U^{(N)}}\bigl(f^{(N)}(\tilde u^{(N)})\bigr)
=\mathbb P\left(\tilde U^{(N-1)}\in f^{(N)}(\tilde u^{(N)})\right).
\end{equation*}
Consequently,
\begin{equation}
\mathbb P(\tilde U^{(N)}=\tilde u^{(N)})=\sum_{\tilde u^{(N-1)}\in f^{(N)}(\tilde u^{(N)})}\mathbb P(\tilde U^{(N-1)}=\tilde u^{(N-1)}).
\end{equation}
Iterating this identity down to the syntactic space gives
\begin{equation}
\mathbb P(\tilde U^{(N)}=\tilde u^{(N)})
=\sum_{u\in\Phi(\tilde u^{(N)})}\mathbb P(U=u).
\end{equation}
\end{proposition}

\begin{prof}
\label{prof:3.4}
The set $f^{(N)}(\tilde u^{(N)})$ is the fiber of $\tilde u^{(N)}$ in the lower-order semantic space. With
$K=f^{(N)}(\tilde u^{(N)})$, the hitting event
$\{\omega:\tilde U^{(N)}(\omega)\cap K\neq\emptyset\}$ is exactly
$\{\tilde U^{(N)}=\tilde u^{(N)}\}$. Hence
\begin{equation*}
\mathbb P(\tilde U^{(N)}=\tilde u^{(N)})
=T_{\tilde U^{(N)}}\bigl(f^{(N)}(\tilde u^{(N)})\bigr).
\end{equation*}
Applying Lemma~\ref{lemma:2.6} at level $N-1$ gives
\begin{align*}
T_{\tilde U^{(N)}}\bigl(f^{(N)}(\tilde u^{(N)})\bigr)
&=\mathbb P\left(\tilde U^{(N-1)}\in f^{(N)}(\tilde u^{(N)})\right)\\
&=\sum_{\tilde u^{(N-1)}\in f^{(N)}(\tilde u^{(N)})}
\mathbb P(\tilde U^{(N-1)}=\tilde u^{(N-1)}).
\end{align*}
It remains to iterate this formula down to the syntactic space. Repeated application gives
\begin{align*}
\mathbb P(\tilde U^{(N)}=\tilde u^{(N)})
&=\sum_{\tilde u^{(N-1)}\in f^{(N)}(\tilde u^{(N)})}
\cdots
\sum_{\tilde u^{(1)}\in f^{(2)}(\tilde u^{(2)})}
\sum_{u\in f^{(1)}(\tilde u^{(1)})}\mathbb P(U=u)\\
&=\sum_{u\in\Phi(\tilde u^{(N)})}\mathbb P(U=u).
\end{align*}
The nested sums are indexed precisely by the syntactic symbols in $\Phi(\tilde u^{(N)})$. Since the quotient fibers are disjoint at each level, no syntactic symbol is counted twice.
\end{prof}

\begin{corollary}
\label{corollary:3.5}
For $N\ge 1$, the semantic entropy of $\tilde U^{(N)}$ is given by
\begin{equation}
H_s(\tilde U^{(N)})=-\sum_{\tilde u^{(N)}}\left(\sum_{\tilde u^{(N-1)}}\mathbb P(\tilde U^{(N-1)}=\tilde u^{(N-1)})\right)\log\left(\sum_{\tilde v^{(N-1)}}\mathbb P(\tilde U^{(N-1)}=\tilde v^{(N-1)})\right),
\end{equation}
where $\tilde u^{(N)}$ ranges over $\tilde{\mathcal U}^{(N)}$, and both $\tilde u^{(N-1)}$ and $\tilde v^{(N-1)}$ range over $f^{(N)}(\tilde u^{(N)})$. 

Equivalently,
\begin{equation}
H_s(\tilde U^{(N)})=-\sum_{\tilde u^{(N)}\in\tilde{\mathcal U}^{(N)}}\left(\sum_{u\in\Phi(\tilde u^{(N)})}\mathbb P(U=u)\right)\log\left(\sum_{v\in\Phi(\tilde u^{(N)})}\mathbb P(U=v)\right).
\end{equation}
\end{corollary}

\begin{proposition}
\label{proposition:3.6}
Let $N\ge 1$, and define the composite quotient map
\begin{equation*}
Q_N:=q_{N-1}\circ q_{N-2}\circ\cdots\circ q_0:\mathcal U\to \tilde{\mathcal U}^{(N)}.
\end{equation*}
Define an equivalence relation $\sim^*$ on $\mathcal U$ by
\begin{equation*}
u\sim^* v\quad\Longleftrightarrow\quad Q_N(u)=Q_N(v),\qquad u,v\in\mathcal U.
\end{equation*}
Let $q^*:\mathcal U\to \mathcal U/{\sim^*}$ denote the quotient map induced by $\sim^*$, and define the equivalent first-order semantic variable $\tilde U^*:=q^*\circ U$. Then there exists a unique bijection $g:\mathcal U/{\sim^*}\to \tilde{\mathcal U}^{(N)}$
such that
\begin{equation*}
Q_N=g\circ q^*.
\end{equation*}
This factorization is represented by the following commutative diagram:
\begin{equation*}
\begin{tikzcd}[column sep=large,row sep=large]
\mathcal U \arrow[rr, "Q_N"] \arrow[dr, "q^*"']
&& \tilde{\mathcal U}^{(N)} \\
& \mathcal U/{\sim^*} \arrow[ur, "g"'] &
\end{tikzcd}
\end{equation*}
Consequently,
\begin{equation}
\tilde U^{(N)}=Q_N\circ U=g\circ q^*\circ U=g\circ \tilde U^*.
\end{equation}
Hence every $N$-th order semantic variable is equivalent to a first-order semantic variable.
\end{proposition}

\begin{prof}
\label{prof:3.6}
By the recursive construction and the definition of $Q_N$,
\begin{equation*}
\tilde U^{(N)}=q_{N-1}\circ q_{N-2}\circ\cdots\circ q_0\circ U=Q_N\circ U.
\end{equation*}

The equivalence relation $\sim^*$ is induced by the fibers of $Q_N$. Thus two syntactic symbols lie in the same $\sim^*$-equivalence class exactly when they have the same image under $Q_N$. Hence $Q_N$ is constant on each $\sim^*$-equivalence class. By the universal property of quotient maps \cite{munkres2000topology}, there exists a unique map $g:\mathcal U/{\sim^*}\to\tilde{\mathcal U}^{(N)}$ such that $Q_N=g\circ q^*$. Explicitly, the factor map $g$ is given by $g([u]_{\sim^*})=Q_N(u)$.

To conclude that the two semantic variables are equivalent, it remains to show that the factor map $g$ is bijective. Since each $q_i$ is surjective, the composite map $Q_N$ is surjective. Thus, for every $\tilde u^{(N)}\in\tilde{\mathcal U}^{(N)}$, there exists $u\in\mathcal U$ such that
\begin{equation*}
Q_N(u)=\tilde u^{(N)}.
\end{equation*}
It follows that
\begin{equation*}
g([u]_{\sim^*})=\tilde u^{(N)},
\end{equation*}
so $g$ is surjective. To prove injectivity, suppose that
\begin{equation*}
g([u]_{\sim^*})=g([v]_{\sim^*}).
\end{equation*}
By the definition of $g$, this means $Q_N(u)=Q_N(v)$. By the definition of $\sim^*$, we have $u\sim^*v$, and hence
\begin{equation*}
[u]_{\sim^*}=[v]_{\sim^*}.
\end{equation*}
Therefore $g$ is injective, and hence $g$ is bijective.

Since all spaces considered here are finite discrete measurable spaces, both $g$ and $g^{-1}$ are measurable. Hence $g$ is a measurable isomorphism. Combining the factorization $Q_N=g\circ q^*$ with $\tilde U^*=q^*\circ U$, we obtain
\begin{equation*}
\tilde U^{(N)}=Q_N\circ U=g\circ q^*\circ U=g\circ\tilde U^*.
\end{equation*}
Thus $\tilde U^{(N)}$ and $\tilde U^*$ are equivalent through the measurable isomorphism $g$. Moreover, for every $A\subseteq\tilde{\mathcal U}^{(N)}$,
\begin{equation*}
(\tilde U^{(N)})^{-1}(A)=(\tilde U^*)^{-1}(g^{-1}(A)).
\end{equation*}
Consequently,
\begin{equation*}
\mathbb P(\tilde U^{(N)}\in A)=\mathbb P(\tilde U^*\in g^{-1}(A)).
\end{equation*}
Therefore, $\tilde U^{(N)}$ and $\tilde U^*$ induce the same event structure and the same probability structure through $g$.
\end{prof}

\begin{remark}
\label{remark:3.7}
Proposition~\ref{proposition:3.6} does not make higher-order semantic variables redundant. The recursive construction describes fine-grained semantic adjustments, such as merging two semantic symbols while leaving the others unchanged. After such layer-by-layer adjustments are made, the final output can still be represented by an equivalent first-order semantic variable induced directly from the syntactic space.
\end{remark}

\begin{theorem}
\label{theorem:3.8}
Let $N\ge 1$. Suppose that the semantic variables $\tilde U^{(0)},\tilde U^{(1)},\ldots,\tilde U^{(N)}$ are generated recursively by quotient maps
\begin{equation*}
\tilde U^{(n)}=q_{n-1}\circ \tilde U^{(n-1)},\qquad 1\le n\le N,
\end{equation*}
Define $H_s(\tilde U^{(0)}):=H(U)$. Then
\begin{equation}
H_s(\tilde U^{(0)})\ge H_s(\tilde U^{(1)})\ge\cdots\ge H_s(\tilde U^{(N)}).
\end{equation}
Moreover, equality between two adjacent layers holds if and only if $q_{n-1}$ does not merge two nonzero-probability symbols into the same equivalence class.
\end{theorem}

\begin{prof}
\label{prof:3.8}
For each $1\le n\le N$, the $n$-th order semantic variable is a deterministic function of the preceding semantic variable: $\tilde U^{(n)}=q_{n-1}\circ \tilde U^{(n-1)}$. Hence $H_s(\tilde U^{(n)}\mid \tilde U^{(n-1)})=0$.
By the chain rule for entropy,
\begin{equation*}
H_s(\tilde U^{(n-1)})=H_s(\tilde U^{(n)})+H_s(\tilde U^{(n-1)}\mid \tilde U^{(n)}).
\end{equation*}
Therefore,
\begin{equation*}
H_s(\tilde U^{(n-1)})-H_s(\tilde U^{(n)})
=H_s(\tilde U^{(n-1)}\mid \tilde U^{(n)})\ge 0.
\end{equation*}
Equality in the adjacent inequality holds if and only if no fiber of $q_{n-1}$ contains two distinct lower-order semantic symbols with positive probability.

Applying this inequality successively for $n=1,2,\ldots,N$ gives
\begin{equation*}
H_s(\tilde U^{(0)})\ge H_s(\tilde U^{(1)})\ge\cdots\ge H_s(\tilde U^{(N)}).
\end{equation*}
\end{prof}

\begin{corollary}
\label{corollary:3.9}
By the chain rule of Shannon entropy and the fact that each higher-order semantic variable is a deterministic function of the preceding lower-order semantic variable, the following identity holds for every $1\le n\le N$:
\begin{equation}
H_s(\tilde U^{(n-1)})-H_s(\tilde U^{(n)})=H_s(\tilde U^{(n-1)}\mid \tilde U^{(n)}).
\end{equation}
Consequently,
\begin{equation}
H(U)-H_s(\tilde U^{(N)})=\sum_{n=1}^{N}H_s(\tilde U^{(n-1)}\mid \tilde U^{(n)})=H(U\mid \tilde U^{(N)}).
\end{equation}
\end{corollary}

This identity identifies the uncertainty removed at each step of depth extension. After $\tilde U^{(n)}$ is observed, the higher-order semantic class is known, but the lower-order semantic symbol inside that class may still be unknown. The conditional entropy $H_s(\tilde U^{(n-1)}\mid \tilde U^{(n)})$ measures this intra-fiber uncertainty. In the context of semantic communication, this residual uncertainty corresponds to lower-order representational variation that need not be resolved when the receiver only requires the higher-order semantic description.

\begin{theorem}
\label{theorem:3.10}
Let $1\le n\le N$, and let $Y$ be an observed target variable defined on the same probability space. The direction of information flow is $\tilde U^{(n-1)}\to\tilde U^{(n)}\to Y$, where $\tilde U^{(n)}$ is the compressed semantic representation. Following the information bottleneck objective \cite{tishby2000informationbottleneckmethod}, for a Lagrange multiplier $\beta>0$ define
\begin{equation}
\mathcal L_\beta(q_{n-1}):=\tilde I_s(\tilde U^{(n-1)};\tilde U^{(n)})-\beta \tilde I_s(\tilde U^{(n)};Y).
\end{equation}
Then the adjacent quotient map satisfies
\begin{equation}
\mathcal L_\beta(q_{n-1})=H_s(\tilde U^{(n)})-\beta \tilde I_s(\tilde U^{(n)};Y).
\end{equation}
Moreover, the same objective admits the decomposition
\begin{equation}
\resizebox{0.90\textwidth}{!}{$\displaystyle
\mathcal L_\beta(q_{n-1})=H_s(\tilde U^{(n-1)})-\beta \tilde I_s(\tilde U^{(n-1)};Y)-\left[H_s(\tilde U^{(n-1)}\mid\tilde U^{(n)})-\beta \tilde I_s(\tilde U^{(n-1)};Y\mid\tilde U^{(n)})\right].
$}
\end{equation}
Consequently, for fixed $\tilde U^{(n-1)}$, $Y$, and $\beta$, minimizing $\mathcal L_\beta(q_{n-1})$ over adjacent quotient maps is equivalent to maximizing
\begin{equation}
\label{eq:theorem_3.10_4}
H_s(\tilde U^{(n-1)}\mid\tilde U^{(n)})-\beta \tilde I_s(\tilde U^{(n-1)};Y\mid\tilde U^{(n)}).
\end{equation}
\end{theorem}

\begin{prof}
\label{prof:3.10}
Since $\tilde U^{(n)}=q_{n-1}\circ\tilde U^{(n-1)}$, the $n$-th semantic variable is a deterministic function of the $(n-1)$-th semantic variable. Hence $H_s(\tilde U^{(n)}\mid\tilde U^{(n-1)})=0$, and therefore $\tilde I_s(\tilde U^{(n-1)};\tilde U^{(n)})=H_s(\tilde U^{(n)})$.
This gives
\begin{equation*}
\mathcal L_\beta(q_{n-1})=H_s(\tilde U^{(n)})-\beta \tilde I_s(\tilde U^{(n)};Y).
\end{equation*}
By the chain rule for semantic entropy,
\begin{equation*}
H_s(\tilde U^{(n)})=H_s(\tilde U^{(n-1)})-H_s(\tilde U^{(n-1)}\mid\tilde U^{(n)}).
\end{equation*}
By the chain rule for mutual information,
\begin{equation*}
\tilde I_s((\tilde U^{(n-1)},\tilde U^{(n)});Y)=\tilde I_s(\tilde U^{(n)};Y)+\tilde I_s(\tilde U^{(n-1)};Y\mid\tilde U^{(n)}).
\end{equation*}
Since $\tilde U^{(n)}$ is a deterministic function of $\tilde U^{(n-1)}$, we also have
\begin{equation*}
\tilde I_s((\tilde U^{(n-1)},\tilde U^{(n)});Y)=\tilde I_s(\tilde U^{(n-1)};Y).
\end{equation*}
Therefore,
\begin{equation*}
\tilde I_s(\tilde U^{(n)};Y)=\tilde I_s(\tilde U^{(n-1)};Y)-\tilde I_s(\tilde U^{(n-1)};Y\mid\tilde U^{(n)}).
\end{equation*}
Substituting these identities into $\mathcal L_\beta(q_{n-1})$ yields
\begin{equation*}
\mathcal L_\beta(q_{n-1})=H_s(\tilde U^{(n-1)})-\beta \tilde I_s(\tilde U^{(n-1)};Y)-\left[H_s(\tilde U^{(n-1)}\mid\tilde U^{(n)})-\beta \tilde I_s(\tilde U^{(n-1)};Y\mid\tilde U^{(n)})\right].
\end{equation*}
The term $H_s(\tilde U^{(n-1)})-\beta \tilde I_s(\tilde U^{(n-1)};Y)$ is independent of the choice of $q_{n-1}$. Therefore, minimizing $\mathcal L_\beta(q_{n-1})$ is equivalent to maximizing the bracketed term.
\end{prof}

\begin{remark}
\label{remark:3.11}
In \eqref{eq:theorem_3.10_4}, $H_s(\tilde U^{(n-1)}\mid\tilde U^{(n)})$ quantifies the intra-fiber semantic details compressed by the quotient map, whereas $\tilde I_s(\tilde U^{(n-1)};Y\mid\tilde U^{(n)})$ represents the target-relevant information sacrificed by erasing those details. Maximizing this difference yields a principled trade-off: lower-order symbols should be merged to increase abstraction only when the loss of information relevant to the downstream task $Y$ remains acceptable.
\end{remark}

\begin{lemma}
\label{lemma:3.12}
Suppose that a quotient map merges exactly two $(n-1)$-th order symbols $\tilde u_1^{(n-1)}$ and $\tilde u_2^{(n-1)}$ into a single $n$-th order symbol $\tilde u^{(n)}$. Let
\begin{equation*}
p_i:=\mathbb P(\tilde U^{(n-1)}=\tilde u_i^{(n-1)}),
\qquad
P_i:=P(Y\mid \tilde U^{(n-1)}=\tilde u_i^{(n-1)}),
\qquad i=1,2,
\end{equation*}
and assume $p_1>0, p_2>0$. Then the conditional distribution of $Y$ given the merged symbol is
\begin{equation*}
P(Y\mid \tilde U^{(n)}=\tilde u^{(n)})
=
\lambda P_1+(1-\lambda)P_2,
\qquad
\lambda:=\frac{p_1}{p_1+p_2}.
\end{equation*}
\end{lemma}

\begin{prof}
For any value $y$ of $Y$, the event $\{\tilde U^{(n)}=\tilde u^{(n)}\}$ is the disjoint union of the two events $\{\tilde U^{(n-1)}=\tilde u_1^{(n-1)}\}$ and $\{\tilde U^{(n-1)}=\tilde u_2^{(n-1)}\}$. Hence
\begin{align*}
P(Y=y\mid \tilde U^{(n)}=\tilde u^{(n)})
&=\frac{\mathbb P(Y=y,\tilde U^{(n)}=\tilde u^{(n)})}{\mathbb P(\tilde U^{(n)}=\tilde u^{(n)})}\\
&=\frac{\mathbb P(Y=y,\tilde U^{(n-1)}=\tilde u_1^{(n-1)})+\mathbb P(Y=y,\tilde U^{(n-1)}=\tilde u_2^{(n-1)})}{p_1+p_2}\\
&=\frac{p_1P_1(y)+p_2P_2(y)}{p_1+p_2} =\lambda P_1(y)+(1-\lambda)P_2(y).
\end{align*}
Since this holds for every $y$, the asserted identity of conditional distributions follows.
\end{prof}

\begin{proposition}
\label{proposition:3.13}
In the setting of Theorem~\ref{theorem:3.10}, consider a local semantic merge. Suppose a new quotient map combines exactly two $(n-1)$-th order symbols, $\tilde u_1^{(n-1)}$ and $\tilde u_2^{(n-1)}$, into a single $n$-th order symbol, while leaving all other symbols unchanged. 

To evaluate this merge, let $p_i := \mathbb P(\tilde U^{(n-1)}=\tilde u_i^{(n-1)})>0$ be their probability masses, and $P_i := P(Y\mid \tilde U^{(n-1)}=\tilde u_i^{(n-1)})$ be their conditional distributions regarding the target $Y$ for $i=1,2$. The newly merged fiber $\tilde u^{(n)}$ has a total probability of $p_1 + p_2$, with internal relative weights $\lambda:=\frac{p_1}{p_1+p_2}$ and $1-\lambda = \frac{p_2}{p_1+p_2}$. By Lemma~\ref{lemma:3.12}, the merged symbol induces the mixed conditional target distribution $\bar P:=\lambda P_1+(1-\lambda)P_2$.

This local merge produces a strictly positive semantic entropy reduction $\Delta H_s$, given by the uncertainty within the new fiber:
\begin{equation}
\label{eq:proposition_3.13_1}
\Delta H_s:=(p_1+p_2)h_2(\lambda),
\end{equation}
where $h_2(\lambda):=-\lambda\log\lambda-(1-\lambda)\log(1-\lambda)$ is the binary entropy function. 

Concurrently, the loss of target-relevant full semantic mutual information, $\Delta\tilde I_s$, is exactly proportional to the weighted Jensen-Shannon divergence between the two original conditional distributions:
\begin{equation}
\label{eq:proposition_3.13_2}
\Delta\tilde I_s:=(p_1+p_2)\operatorname{JS}_{\lambda}(P_1,P_2),
\end{equation}
where $\operatorname{JS}_{\lambda}(P_1,P_2):=\lambda D_{\mathrm{KL}}(P_1\Vert\bar P)+(1-\lambda)D_{\mathrm{KL}}(P_2\Vert\bar P)$. 

The adjacent-layer information bottleneck objective $\mathcal{L}_\beta$ decreases if and only if the entropy gain surpasses the target information loss penalized by $\beta$:
\begin{equation}
\label{eq:proposition_3.13_3}
\Delta H_s>\beta\Delta\tilde I_s.
\end{equation}
\end{proposition}

\begin{prof}
Since the quotient map only alters $\tilde u_1^{(n-1)}$ and $\tilde u_2^{(n-1)}$, the entropy and full semantic mutual information contributions from all other semantic symbols remain identical and completely cancel out in the difference. 

For the semantic entropy reduction, evaluating the difference on the isolated terms yields:
\begin{equation*}
\Delta H_s=-p_1\log p_1-p_2\log p_2+(p_1+p_2)\log(p_1+p_2).
\end{equation*}
Factoring out $(p_1+p_2)$ and substituting $\lambda$ directly produces \eqref{eq:proposition_3.13_1}.

For the full semantic mutual information, use the identity
\begin{equation*}
\tilde I_s(\tilde X;Y)=H_s(Y)-H_s(Y\mid \tilde X).
\end{equation*}
The distribution of $Y$ is unchanged under the quotient map. Let $\mathcal I$ denote the unchanged $(n-1)$-th order symbols, with probability masses $p_i$ and conditional target distributions $P_i$. Expanding the conditional entropies gives
\begin{align*}
\Delta\tilde I_s
&=H_s(Y\mid\tilde U^{(n)})-H_s(Y\mid\tilde U^{(n-1)})\\
&=\left[\sum_{i\in\mathcal I}p_iH_s(P_i)+(p_1+p_2)H_s(\bar P)\right] -\left[\sum_{i\in\mathcal I}p_iH_s(P_i)+p_1H_s(P_1)+p_2H_s(P_2)\right]\\
&=(p_1+p_2)H_s(\bar P)-p_1H_s(P_1)-p_2H_s(P_2)\\
&=(p_1+p_2)\left[H_s(\bar P)-\lambda H_s(P_1)-(1-\lambda)H_s(P_2)\right].
\end{align*}
The bracketed term is the entropy form of the weighted Jensen-Shannon divergence, which is equivalent to $\operatorname{JS}_{\lambda}(P_1,P_2)=\lambda D_{\mathrm{KL}}(P_1\Vert\bar P)+(1-\lambda)D_{\mathrm{KL}}(P_2\Vert\bar P)$. This proves \eqref{eq:proposition_3.13_2}. Since the local change of $\mathcal L_\beta$ is $-\Delta H_s+\beta\Delta\tilde I_s$, the objective decreases precisely when \eqref{eq:proposition_3.13_3} holds.
\end{prof}

\begin{proposition}
\label{proposition:3.14}
Let $U$ and $V$ be two syntactic variables on the same syntactic space $\mathcal U$ with possibly different probability distributions $P_U$ and $P_V$. Suppose they share the same semantic space $\tilde{\mathcal U}=\mathcal U/{\sim}$, with the corresponding quotient map $q:\mathcal U\to\tilde{\mathcal U}$. Define the semantic variables $\tilde U:=q\circ U$ and $\tilde V:=q\circ V$.
The total variation distance between $P_U$ and $P_V$ is defined by
\begin{equation*}
\delta(P_U,P_V):=\sup_{A\in 2^{\mathcal U}}|P_U(A)-P_V(A)|
=\frac{1}{2}\sum_{u\in\mathcal U}|P_U(u)-P_V(u)|,
\end{equation*}
and $\delta(P_{\tilde U},P_{\tilde V})$ is defined analogously on $\tilde{\mathcal U}$.
Then
\begin{equation}
\label{eq:proposition_3.14_1}
\delta(P_{\tilde U},P_{\tilde V})\le\delta(P_U,P_V).
\end{equation}
Moreover, for a non-singleton semantic space, the Fannes--Audenaert inequality \cite{Audenaert_2007} gives
\begin{equation}
\label{eq:proposition_3.14_2}
\left|H_s(\tilde U)-H_s(\tilde V)\right|
\le h_2\left(\delta(P_{\tilde U},P_{\tilde V})\right)
+\delta(P_{\tilde U},P_{\tilde V})\log\left(|\tilde{\mathcal U}|-1\right),
\end{equation}
where $h_2(x):=-x\log x-(1-x)\log(1-x)$ denotes the binary entropy function. Consequently, as the maximum probability discrepancy between $P_U$ and $P_V$ over all events tends to zero,
\begin{equation}
\label{eq:proposition_3.14_3}
\lim_{\delta(P_U,P_V)\to0}
\left|H_s(\tilde U)-H_s(\tilde V)\right|=0.
\end{equation}
\end{proposition}

\begin{prof}
For any $\tilde u\in\tilde{\mathcal U}$, by the definition of the induced semantic distributions, $P_{\tilde U}(\tilde u)=\sum_{u\in f(\tilde u)}P_U(u)$ and $P_{\tilde V}(\tilde u)=\sum_{u\in f(\tilde u)}P_V(u)$.
Therefore,
\begin{align*}
2\delta(P_{\tilde U},P_{\tilde V})
&=\sum_{\tilde u\in\tilde{\mathcal U}}
\left|P_{\tilde U}(\tilde u)-P_{\tilde V}(\tilde u)\right| \\
&=\sum_{\tilde u\in\tilde{\mathcal U}}
\left|\sum_{u\in f(\tilde u)}\left(P_U(u)-P_V(u)\right)\right| \le\sum_{\tilde u\in\tilde{\mathcal U}}
\sum_{u\in f(\tilde u)}\left|P_U(u)-P_V(u)\right|.
\end{align*}
Since $\{f(\tilde u):\tilde u\in\tilde{\mathcal U}\}$ forms a partition of $\mathcal U$, we have
\begin{equation*}
2\delta(P_{\tilde U},P_{\tilde V})
\le\sum_{u\in\mathcal U}\left|P_U(u)-P_V(u)\right| =2\delta(P_U,P_V).
\end{equation*}
Hence, $\delta(P_{\tilde U},P_{\tilde V})\le\delta(P_U,P_V)$.

If $\tilde{\mathcal U}$ is a singleton, then $\tilde U$ and $\tilde V$ are both constant, so their semantic entropies are zero and \eqref{eq:proposition_3.14_3} holds trivially. Otherwise, since $P_{\tilde U}$ and $P_{\tilde V}$ are probability distributions on the same semantic space, the Fannes--Audenaert inequality \cite{Audenaert_2007} gives
\begin{equation*}
\left|H_s(\tilde U)-H_s(\tilde V)\right|
\le h_2\left(\delta(P_{\tilde U},P_{\tilde V})\right)
+\delta(P_{\tilde U},P_{\tilde V})\log\left(|\tilde{\mathcal U}|-1\right).
\end{equation*}
Thus, \eqref{eq:proposition_3.14_2} follows directly from the Fannes--Audenaert inequality. By \eqref{eq:proposition_3.14_1}, $\delta(P_U,P_V)\to0$ implies $\delta(P_{\tilde U},P_{\tilde V})\to0$. Moreover, \eqref{eq:proposition_3.14_2} gives
\begin{equation*}
0\le\left|H_s(\tilde U)-H_s(\tilde V)\right|
\le h_2\left(\delta(P_{\tilde U},P_{\tilde V})\right)
+\delta(P_{\tilde U},P_{\tilde V})\log\left(|\tilde{\mathcal U}|-1\right).
\end{equation*}
As $\delta(P_{\tilde U},P_{\tilde V})\to0$, the convention $0\log0=0$ gives $h_2\left(\delta(P_{\tilde U},P_{\tilde V})\right)\to0$, while the finiteness of $\tilde{\mathcal U}$ gives $\delta(P_{\tilde U},P_{\tilde V})\log\left(|\tilde{\mathcal U}|-1\right)\to0$. Hence the upper bound tends to zero, and the squeeze theorem yields \eqref{eq:proposition_3.14_3}.
\end{prof}

The analysis in this section shows that successive quotient maps organize the abstraction from syntactic variables to higher-order semantic variables into a hierarchical process that can be decomposed, quantified, and optimized layer by layer. Although the final semantic variable can be obtained directly through the composite quotient map, the intermediate semantic levels retain their own operational significance, since they allow semantic communication systems to represent, transmit, and recover semantic information at different levels of abstraction according to task objectives and available communication resources. Future work may investigate how to learn hierarchically consistent chains of quotient maps from data and task objectives and use them to develop scalable semantic coding, task-adaptive semantic transmission, and training criteria aligned with multilayer neural encoders.
\section{Breadth Extension of Semantic Variables}
\label{sec:4}

The previous section shows that successive quotient maps induce a non-increasing chain of semantic entropies. This characterizes the entropy-reduction effect of depth extension, but it does not guarantee that the resulting quotient space preserves a meaningful distinguishability structure. If only entropy reduction is pursued, the trivial quotient map may collapse all syntactic symbols into a single semantic symbol. If no merging is allowed, the system remains at the level of pointwise syntactic representation. Hence, depth extension must be complemented by breadth extension, which studies the geometry of synonymous sets.

In a semantic communication system, each synonymous set can be interpreted as the collection of syntactic representations associated with a semantic symbol. The quotient map merges different syntactic expressions within the same set into a common semantic symbol. Therefore, when the receiver is concerned only with the corresponding semantic level, it needs to recover only the semantic class to which the received representation belongs, rather than reconstructing the specific syntactic expression. Under this interpretation, breadth extension examines the validity of a given synonymous partition with respect to the task evaluation and metric structure, including the allowable variation of evaluation scores within each synonymous set, the required separation scale between distinct synonymous sets, and the number of regular synonymous sets that can coexist within a given syntactic space at a prescribed resolution.

In view of Proposition~\ref{proposition:3.6}, it suffices to analyze breadth extension at the first semantic level. Let $(\mathcal U,d_{\mathcal U})$ be a finite syntactic metric space and let $\tilde{\mathcal U}$ be its first-order semantic space. At this level, the analysis concerns evaluation stability within each fiber $f(\tilde u)\subseteq\mathcal U$ and distinguishability between distinct fibers.

\begin{definition}
\label{definition:4.1}
A pointwise evaluation function is a map $\mathcal T:\mathcal U\to\mathbb R$ with a controlled Lipschitz constant $L\ge0$ with respect to $d_{\mathcal U}$, namely
\begin{equation}
|\mathcal T(u)-\mathcal T(v)|
\le
L d_{\mathcal U}(u,v),
\qquad \forall u,v\in\mathcal U.
\end{equation}
For $u\in\mathcal U$, the value $\mathcal T(u)$ represents the task evaluation of the syntactic symbol $u$. Throughout this section, larger values of $\mathcal T$ are regarded as better.
\end{definition}

\begin{remark}
\label{remark:4.2}
The equivalence relation $\sim$ and the evaluation function $\mathcal T$ play different roles. The equivalence relation $\sim$ determines the quotient space $\tilde{\mathcal U}$, whereas $\mathcal T$ is an external task-dependent evaluation on syntactic symbols. In particular, $\mathcal T$ itself induces
\begin{equation*}
u\sim_{\mathcal T}v
\quad\Longleftrightarrow\quad
\mathcal T(u)=\mathcal T(v).
\end{equation*}
This induced equivalence relation $\sim_{\mathcal T}$ is a special case rather than the general setting. In general, a synonymous set $f(\tilde u)$ may contain syntactic symbols with different evaluation scores.

Since $\mathcal U$ is finite, the existence of some finite Lipschitz constant is immediate. Following Shannon's fidelity-criterion viewpoint \cite{5311476}, $d_{\mathcal U}$ is chosen as a task-relevant distance on syntactic symbols. Thus, the Lipschitz requirement concerns the controlled size of $L$ for the fixed pair $(d_{\mathcal U},\mathcal T)$, rather than its mere existence. Equivalently, nearby syntactic symbols should not have widely separated evaluation scores.
\end{remark}

\begin{definition}
\label{definition:4.3}
Let $\mathcal T:\mathcal U\to\mathbb R$ be a pointwise evaluation function. The set-level evaluation function is defined by
\begin{equation}
\tilde{\mathcal T}:2^{\mathcal U}\setminus\{\varnothing\}\to\mathbb R,
\qquad
\tilde{\mathcal T}(A):=\inf_{u\in A}\mathcal T(u).
\end{equation}
For a semantic symbol $\tilde u\in\tilde{\mathcal U}$, the value
\begin{equation*}
\tilde{\mathcal T}(f(\tilde u))
=
\inf_{u\in f(\tilde u)}\mathcal T(u)
\end{equation*}
is the worst-case evaluation of its synonymous set.
\end{definition}

\begin{remark}
\label{remark:4.4}
The set-level evaluation is monotone non-increasing with respect to set inclusion. Indeed, if $A\subseteq B$, then
\begin{equation*}
\tilde{\mathcal T}(B)=\inf_{u\in B}\mathcal T(u)
\le
\inf_{u\in A}\mathcal T(u)
=\tilde{\mathcal T}(A).
\end{equation*}
Hence, semantic merging cannot improve the worst-case set-level evaluation of a fiber. Enlarging a fiber may yield a coarser semantic representation, but its guaranteed evaluation is constrained by the weakest syntactic representative included in the merged set. An admissible merge must therefore trade semantic compression against the possible degradation of $\tilde{\mathcal T}$.
\end{remark}

\begin{lemma}
\label{lemma:4.5}
Let $d_{\mathrm H}$ be the Hausdorff distance in Definition~\ref{definition:2.14}. Then, for any nonempty subsets $A,B\subseteq\mathcal U$,
\begin{equation}
\left|
\tilde{\mathcal T}(A)-\tilde{\mathcal T}(B)
\right|
\le
L d_{\mathrm H}(A,B).
\end{equation}
\end{lemma}

\begin{prof}
\label{prof:4.5}
By symmetry in $A$ and $B$, it suffices to consider the case $\tilde{\mathcal T}(A)\ge \tilde{\mathcal T}(B)$.
Since $B$ is finite, the infimum defining $\tilde{\mathcal T}(B)$ is attained.
Choose $b^\ast\in B$ such that $\mathcal T(b^\ast)=\tilde{\mathcal T}(B)$.
By Definition~\ref{definition:2.14},
\begin{equation*}
d_{\mathcal U}(b^\ast,A)\le d_{\mathrm H}(A,B).
\end{equation*}
Since $A$ is finite, the infimum in $d_{\mathcal U}(b^\ast,A)$ is attained. Hence there exists $a^\ast\in A$ such that
\begin{equation*}
d_{\mathcal U}(a^\ast,b^\ast)\le d_{\mathrm H}(A,B).
\end{equation*}
Moreover, since $\tilde{\mathcal T}(A)$ is the infimum of $\mathcal T$ over $A$, we have $\tilde{\mathcal T}(A)\le \mathcal T(a^\ast)$. Together with $\mathcal T(b^\ast)=\tilde{\mathcal T}(B)$ and the assumption $\tilde{\mathcal T}(A)\ge\tilde{\mathcal T}(B)$, this gives
\begin{equation*}
\left|
\tilde{\mathcal T}(A)-\tilde{\mathcal T}(B)
\right|
=\tilde{\mathcal T}(A)-\tilde{\mathcal T}(B)
\le\mathcal T(a^\ast)-\mathcal T(b^\ast)
\le L d_{\mathcal U}(a^\ast,b^\ast)
\le L d_{\mathrm H}(A,B).
\end{equation*}
\end{prof}

\begin{corollary}
\label{corollary:4.6}
For any nonempty subset $A\subseteq\mathcal U$, define its diameter by
\begin{equation*}
\operatorname{diam}(A):=\sup_{u,v\in A}d_{\mathcal U}(u,v).
\end{equation*}
Then the evaluation range of $\mathcal T$ on $A$ satisfies
\begin{equation}
\label{eq:corollary_4.6_1}
\Delta\tilde{\mathcal T}(A):=
\sup_{u\in A}\mathcal T(u) - \inf_{u\in A}\mathcal T(u) \le
L\operatorname{diam}(A).
\end{equation}
In particular, for any semantic symbol $\tilde u\in\tilde{\mathcal U}$, its synonymous set $f(\tilde u)$ satisfies
\begin{equation}
\label{eq:corollary_4.6_2}
\Delta\tilde{\mathcal T}(f(\tilde u))
\le
L\operatorname{diam}(f(\tilde u)).
\end{equation}
\end{corollary}

\begin{prof}
\label{prof:4.6}
Since $A$ is finite, choose $u^+\in A$ such that $\mathcal T(u^+)=\sup_{u\in A}\mathcal T(u)$.
Since $\tilde{\mathcal T}(A)=\inf_{u\in A}\mathcal T(u)$ and $\tilde{\mathcal T}(\{u^+\})=\mathcal T(u^+)$, Lemma~\ref{lemma:4.5} gives
\begin{equation*}
\Delta\tilde{\mathcal T}(A)
=
\left|
\tilde{\mathcal T}(\{u^+\})
-
\tilde{\mathcal T}(A)
\right|
\le
L d_{\mathrm H}(\{u^+\},A).
\end{equation*}
Because $u^+\in A$, we have
\begin{equation*}
d_{\mathrm H}(\{u^+\},A)\le \operatorname{diam}(A).
\end{equation*}
Therefore,
\begin{equation*}
\Delta\tilde{\mathcal T}(A)
\le
L\operatorname{diam}(A).
\end{equation*}
Taking $A=f(\tilde u)$ yields the desired intra-fiber evaluation-range bound.
\end{prof}

\begin{remark}
\label{remark:4.7}
Corollary~\ref{corollary:4.6} gives a metric reason for controlling the size of synonymous sets. A fiber with large diameter may have a large evaluation range, so the same semantic symbol can correspond to heterogeneous downstream behavior. In this sense, large fibers may introduce intra-fiber uncertainty in semantics.
\end{remark}

\begin{definition}
\label{definition:4.8}
Let $A\subseteq\mathcal U$ be a nonempty subset. For $\varepsilon\ge0$, the set $A$ is called $\varepsilon$-evaluation stable if
\begin{equation*}
\Delta\tilde{\mathcal T}(A)\le\varepsilon.
\end{equation*}

For a semantic symbol $\tilde u\in\tilde{\mathcal U}$, we say that $\tilde u$ is $\varepsilon$-evaluation stable if its synonymous set $f(\tilde u)$ is $\varepsilon$-evaluation stable, that is $\Delta\tilde{\mathcal T}(f(\tilde u))\le\varepsilon$.
\end{definition}

\begin{definition}
\label{definition:4.9}
Let $(\mathcal U,d_{\mathcal U})$ be a metric space. A subset $S\subseteq\mathcal U$ is said to be $r$-chain connected if for any pair of points $u,v\in S$, there exists a finite sequence of points $x_0,x_1,\ldots,x_k\in S$ such that $x_0=u$, $x_k=v$, and
\begin{equation*}
d_{\mathcal U}(x_{i-1},x_i)\le r,
\qquad i=1,\ldots,k.
\end{equation*}
Correspondingly, a semantic symbol $\tilde u\in\tilde{\mathcal U}$ is called $r$-chain connected if its synonymous set $f(\tilde u)$ is $r$-chain connected in the syntactic space.
\end{definition}

\begin{remark}
\label{remark:4.10}
We use the same scale $r$ for both the internal covering number $N_s(\tilde u,r)$ and $r$-chain connectedness. In the syntactic metric space $(\mathcal U,d_{\mathcal U})$, syntactic balls of radius $r$ may be viewed as local neighborhoods at resolution $r$. Thus $N_s(\tilde u,r)$ measures the local covering complexity of $f(\tilde u)$. The condition of $r$-chain connectedness requires that any two syntactic representatives in $f(\tilde u)$ can be joined by a finite sequence of local steps, each of length at most $r$, and therefore prevents the same set from splitting into components separated at scale $r$.
\end{remark}

\begin{definition}
\label{definition:4.11}
Let $\varepsilon\ge0$ and $r>0$. A semantic symbol $\tilde u\in\tilde{\mathcal U}$ is called $(\varepsilon,r)$-regular if its synonymous set $f(\tilde u)$ is $\varepsilon$-evaluation stable and $r$-chain connected. When no confusion can arise, $f(\tilde u)$ is simply called a regular synonymous set.
\end{definition}

\begin{proposition}
\label{proposition:4.12}
Let $\tilde u\in\tilde{\mathcal U}$ be a semantic symbol, and assume that $f(\tilde u)$ is $r$-chain connected for some $r>0$. Let $\mathcal C:=\{B_{\mathcal U}(c_i,r)\}_{i=1}^{N_s(\tilde u,r)}$ be an $r$-cover of $f(\tilde u)$ attaining the internal covering number $N_s(\tilde u,r)$, and set $S_i:=f(\tilde u)\cap B_{\mathcal U}(c_i,r)$. Define the associated graph $\mathcal G_{\mathcal C}$ by taking the balls in $\mathcal C$ as vertices and joining two distinct vertices $B_{\mathcal U}(c_i,r)$ and $B_{\mathcal U}(c_j,r)$ whenever there exist points $x\in S_i$ and $y\in S_j$ such that $d_{\mathcal U}(x,y)\le r$.
Then $\mathcal G_{\mathcal C}$ is connected. Denoting its diameter with respect to shortest-path distance by $D(\mathcal G_{\mathcal C})$, the intra-fiber evaluation range satisfies
\begin{equation}
\Delta\tilde{\mathcal T}(f(\tilde u))
\le
L\operatorname{diam}(f(\tilde u))
\le
Lr\bigl(3D(\mathcal G_{\mathcal C})+2\bigr)
\le
Lr\bigl(3N_s(\tilde u,r)-1\bigr).
\end{equation}
Consequently, $\tilde u$ is $(\varepsilon,r)$-regular whenever $\varepsilon\ge Lr\bigl(3N_s(\tilde u,r)-1\bigr)$. For the fixed cover $\mathcal C$, it suffices to require $\varepsilon\ge Lr\bigl(3D(\mathcal G_{\mathcal C})+2\bigr)$.
\end{proposition}

\begin{prof}
By Corollary~\ref{corollary:4.6}, it suffices to bound the diameter of $f(\tilde u)$. Since $c_i\in f(\tilde u)$, each $S_i$ is nonempty.

\begin{center}
\begin{tikzpicture}[x=1cm,y=1cm,>=stealth,scale=0.92]
\draw[dashed] (2.2,0.08) ellipse [x radius=3.75,y radius=1.25];
\node at (2.55,1.1) {$f(\tilde u)$};

\draw[fill=gray!10] (0,0) circle (0.85);
\draw[fill=gray!10] (1.35,0.35) circle (0.85);
\draw[fill=gray!10] (2.75,0.05) circle (0.85);
\draw[fill=gray!10] (4.2,0.25) circle (0.85);

\fill (0,0) circle (1.2pt) node[below] {$c_i$};
\fill (1.35,0.35) circle (1.2pt) node[above] {$c_{m_1}$};
\fill (2.75,0.05) circle (1.2pt) node[below] {$c_{m_2}$};
\fill (4.2,0.25) circle (1.2pt) node[above] {$c_j$};

\fill (-0.25,0.18) circle (1.5pt) node[left] {$a=x_0$};
\fill (0.85,0.18) circle (1.5pt) node[below] {$x_1$};
\fill (1.85,0.38) circle (1.5pt) node[above] {$x_2$};
\fill (3.2,0.22) circle (1.5pt) node[below] {$x_3$};
\fill (4.45,0.02) circle (1.5pt) node[right] {$b=x_k$};

\draw[->] (-0.16,0.18) -- (0.76,0.18);
\draw[->] (0.95,0.20) -- (1.75,0.35);
\draw[->] (1.95,0.36) -- (3.1,0.24);
\draw[->] (3.3,0.19) -- (4.34,0.04);
\node at (2.2,-1.38) {$d_{\mathcal U}(x_{\ell-1},x_\ell)\le r$};

\draw[->] (0,-1.75) -- (0,-2.25);
\draw[->] (1.35,-1.75) -- (1.35,-2.25);
\draw[->] (2.75,-1.75) -- (2.75,-2.25);
\draw[->] (4.2,-1.75) -- (4.2,-2.25);

\node[circle,draw,inner sep=2pt] (vi) at (0,-2.7) {$i$};
\node[circle,draw,inner sep=2pt] (v1) at (1.35,-2.7) {$m_1$};
\node[circle,draw,inner sep=2pt] (v2) at (2.75,-2.7) {$m_2$};
\node[circle,draw,inner sep=2pt] (vj) at (4.2,-2.7) {$j$};
\draw (vi) -- (v1) -- (v2) -- (vj);
\node at (2.15,-3.45) {path in $\mathcal G_{\mathcal C}$};
\end{tikzpicture}

\end{center}

We first show that $\mathcal G_{\mathcal C}$ is connected. Take any two vertices $i$ and $j$, and choose points $a\in S_i$ and $b\in S_j$. Since $f(\tilde u)$ is $r$-chain connected, there exists a finite sequence $x_0,x_1,\ldots,x_k\in f(\tilde u)$ such that $x_0=a$, $x_k=b$, and $d_{\mathcal U}(x_{\ell-1},x_\ell)\le r, \ell=1,\ldots,k.$

For each $x_\ell$, choose an index $m_\ell$ such that $x_\ell\in S_{m_\ell}$, choosing $m_0=i$ and $m_k=j$. If $m_{\ell-1}\ne m_\ell$, then $x_{\ell-1}\in S_{m_{\ell-1}}$, $x_\ell\in S_{m_\ell}$, and $d_{\mathcal U}(x_{\ell-1},x_\ell)\le r$; hence the vertices $m_{\ell-1}$ and $m_\ell$ are adjacent in $\mathcal G_{\mathcal C}$. Thus, after deleting consecutive repetitions, the sequence $m_0,m_1,\ldots,m_k$ defines a walk in $\mathcal G_{\mathcal C}$ from $i$ to $j$. Hence a path from $i$ to $j$ exists. Since $i$ and $j$ were arbitrary, $\mathcal G_{\mathcal C}$ is connected.

Now take arbitrary $u,v\in f(\tilde u)$. Choose indices $s$ and $t$ such that $u\in B_{\mathcal U}(c_s,r)$ and $v\in B_{\mathcal U}(c_t,r)$. Since $\mathcal G_{\mathcal C}$ is connected, there is a path from $s$ to $t$ of length at most $D(\mathcal G_{\mathcal C})$. For each edge of this path, say between vertices $p$ and $q$, the definition of $\mathcal G_{\mathcal C}$ gives points $x\in S_p$ and $y\in S_q$ with $d_{\mathcal U}(x,y)\le r$. Since $x\in B_{\mathcal U}(c_p,r)$ and $y\in B_{\mathcal U}(c_q,r)$, the triangle inequality gives
\begin{equation*}
d_{\mathcal U}(c_p,c_q)
\le
d_{\mathcal U}(c_p,x)
+
d_{\mathcal U}(x,y)
+
d_{\mathcal U}(y,c_q)
\le
3r.
\end{equation*}
Summing this estimate along the path from $s$ to $t$ gives $d_{\mathcal U}(c_s,c_t)\le 3rD(\mathcal G_{\mathcal C})$.
Applying the triangle inequality once more yields
\begin{equation*}
\begin{aligned}
d_{\mathcal U}(u,v)
&\le
d_{\mathcal U}(u,c_s)
+
d_{\mathcal U}(c_s,c_t)
+
d_{\mathcal U}(c_t,v)\\
&\le
r+3rD(\mathcal G_{\mathcal C})+r = r\bigl(3D(\mathcal G_{\mathcal C})+2\bigr).
\end{aligned}
\end{equation*}
Since this holds for all $u,v\in f(\tilde u)$, we obtain
\begin{equation*}
\operatorname{diam}(f(\tilde u))
\le
r\bigl(3D(\mathcal G_{\mathcal C})+2\bigr).
\end{equation*}
Finally, because $\mathcal G_{\mathcal C}$ is a connected graph with $N_s(\tilde u,r)$ vertices, its diameter is at most $N_s(\tilde u,r)-1$. Hence
\begin{equation*}
r\bigl(3D(\mathcal G_{\mathcal C})+2\bigr)
\le
r\bigl[3(N_s(\tilde u,r)-1)+2\bigr]
=
r\bigl(3N_s(\tilde u,r)-1\bigr).
\end{equation*}
Combining these inequalities gives
\begin{equation*}
\Delta\tilde{\mathcal T}(f(\tilde u))
\le
L\operatorname{diam}(f(\tilde u))
\le
Lr\bigl(3D(\mathcal G_{\mathcal C})+2\bigr)
\le
Lr\bigl(3N_s(\tilde u,r)-1\bigr),
\end{equation*}
which proves the claim.
\end{prof}

\begin{corollary}
\label{corollary:4.13}
Let $\mathcal C_i$ and $\mathcal C_j$ be two finite families of syntactic $r$-balls, and set
\begin{equation*}
C_i:=\bigcup_{B\in\mathcal C_i}B,
\qquad
C_j:=\bigcup_{B\in\mathcal C_j}B.
\end{equation*}
Assume that $C_i$ and $C_j$ are nonempty and $r$-chain connected. Define
\begin{equation*}
d_{\inf}(C_i,C_j):=\inf_{x\in C_i,\ y\in C_j}d_{\mathcal U}(x,y).
\end{equation*}
Then
\begin{equation}
C_i\cup C_j\text{ is }r\text{-chain connected}
\quad\Longleftrightarrow\quad
d_{\inf}(C_i,C_j)\le r.
\end{equation}
\end{corollary}

\begin{prof}
\label{prof:4.13}
Suppose first that $d_{\inf}(C_i,C_j)\le r$. Since $\mathcal U$ is finite, the infimum is attained, so there exist $x^\ast\in C_i$ and $y^\ast\in C_j$ such that $d_{\mathcal U}(x^\ast,y^\ast)\le r$. Let $x,y\in C_i\cup C_j$. If both points lie in the same set, then they are connected by the $r$-chain connectedness of that set. It remains to consider the case $x\in C_i$ and $y\in C_j$. Since $C_i$ is $r$-chain connected, there is an $r$-chain in $C_i$ from $x$ to $x^\ast$. Since $C_j$ is $r$-chain connected, there is an $r$-chain in $C_j$ from $y^\ast$ to $y$. Adding the bridge $x^\ast,y^\ast$ between the two chains gives an $r$-chain from $x$ to $y$ in $C_i\cup C_j$. The case $x\in C_j$ and $y\in C_i$ is symmetric. Hence $C_i\cup C_j$ is $r$-chain connected.

Conversely, suppose that $C_i\cup C_j$ is $r$-chain connected. If $C_i\cap C_j\ne\varnothing$, then $d_{\inf}(C_i,C_j)=0\le r$. Otherwise, choose $x\in C_i$ and $y\in C_j$. There exists an $r$-chain $z_0,z_1,\ldots,z_m\in C_i\cup C_j$ with $z_0=x$, $z_m=y$, and $d_{\mathcal U}(z_{\ell-1},z_\ell)\le r$ for all $\ell$. Let $\ell$ be the first index such that $z_\ell\in C_j$. Since $C_i\cap C_j=\varnothing$, we have $z_{\ell-1}\in C_i$. Therefore
\begin{equation*}
d_{\inf}(C_i,C_j)
\le
d_{\mathcal U}(z_{\ell-1},z_\ell)
\le r.
\end{equation*}
This proves the equivalence.
\end{prof}

\begin{lemma}
\label{lemma:4.14}
Let $X\subseteq\mathcal U$ be nonempty and let $r>0$. Define the packing number of $X$ at radius $r/2$ by
\begin{equation}
\mathcal P_{\mathcal{U}}\left(X,\frac r2\right)
:=
\max\left\{
k\in\mathbb N:
\begin{array}{l}
\exists x_1,\ldots,x_k\in X \text{ such that}\\
B_{\mathcal U}\left(x_i,\frac r2\right)\cap B_{\mathcal U}\left(x_j,\frac r2\right)=\varnothing,\quad i\ne j
\end{array}
\right\}.
\end{equation}
Then
\begin{equation}
\label{eq:lemma_4.14_1}
N_{\mathcal U}(X,r)
\le
\mathcal P_{\mathcal{U}}\left(X,\frac r2\right)
\le
N_{\mathcal U}\left(X,\frac r2\right).
\end{equation}
\end{lemma}

\begin{prof}
\label{prof:4.14}
Since $X$ is finite, the maximum in the definition of
$\mathcal P_{\mathcal{U}}(X,r/2)$ is attained. Let $P\subseteq X$ be a set
with $|P|=\mathcal P_{\mathcal{U}}(X,r/2)$ such that the balls
$B_{\mathcal U}(p,r/2)$, $p\in P$, are pairwise disjoint. Thus $P$ is the
set of centers of a maximum $r/2$-packing of $X$.

We first prove $N_{\mathcal U}(X,r)\le \mathcal P_{\mathcal{U}}(X,r/2)$. It suffices to show that the enlarged balls $B_{\mathcal U}(p,r)$, $p\in P$, cover $X$. Let $x\in X$ be arbitrary. If
$B_{\mathcal U}(x,r/2)$ were disjoint from every ball $B_{\mathcal U}(p,r/2)$ with $p\in P$, then $\{B_{\mathcal U}(p,r/2):p\in P\}\cup\{B_{\mathcal U}(x,r/2)\}$ would be a family of pairwise disjoint $r/2$-balls with centers in $X$ and cardinality $|P|+1$, contradicting the maximality of $P$. Hence there exists $p\in P$ for which the intersection is nonempty. Choose $z\in B_{\mathcal U}(x,r/2)\cap B_{\mathcal U}(p,r/2)$. The triangle inequality gives
\begin{equation*}
d_{\mathcal U}(x,p)
\le
d_{\mathcal U}(x,z)+d_{\mathcal U}(z,p)
\le r.
\end{equation*}
Thus $x\in B_{\mathcal U}(p,r)$. Since $x\in X$ was arbitrary,
\begin{equation*}
X\subseteq \bigcup_{p\in P}B_{\mathcal U}(p,r).
\end{equation*}
Because all centers in $P$ belong to $X$, this is an internal $r$-cover of $X$. Therefore
\begin{equation*}
N_{\mathcal U}(X,r)
\le
|P|
=
\mathcal P_{\mathcal{U}}\left(X,\frac r2\right).
\end{equation*}

It remains to prove $\mathcal P_{\mathcal{U}}(X,r/2)\le N_{\mathcal U}(X,r/2)$. Choose an internal $(r/2)$-cover attaining $N_{\mathcal U}(X,r/2)$:
\begin{equation*}
X\subseteq
\bigcup_{\ell=1}^{N_{\mathcal U}(X,r/2)}B_{\mathcal U}\left(c_\ell,\frac r2\right),
\qquad c_\ell\in X.
\end{equation*}
Since $P\subseteq X$, the same cover covers all points of $P$. We claim that each covering ball contains at most one point of $P$. Indeed, suppose that for some $\ell$ there exist distinct points $p,q\in P$ such that
$p,q\in B_{\mathcal U}(c_\ell,r/2)$. By symmetry of the metric, $c_\ell\in B_{\mathcal U}(p,r/2)\cap B_{\mathcal U}(q,r/2)$, which contradicts the disjointness of the packing balls centered at points of $P$. Hence each covering ball contains at most one point of $P$. Since these balls cover all points of $P$, it follows that $|P|\le N_{\mathcal U}(X,r/2)$. Therefore
\begin{equation*}
\mathcal P_{\mathcal{U}}\left(X,\frac r2\right)
=
|P|
\le
N_{\mathcal U}\left(X,\frac r2\right).
\end{equation*}
Combining the two inequalities proves \eqref{eq:lemma_4.14_1}.
\end{prof}

\begin{theorem}
\label{theorem:4.15}
Let $(\mathcal U,d_{\mathcal U})$ be a finite metric space, and let
$q:\mathcal U\to\tilde{\mathcal U}$ be a quotient map whose fibers form
$M$ $(\varepsilon,r)$-regular synonymous sets
$f(\tilde u_1),\ldots,f(\tilde u_M)$. Suppose these synonymous sets have a common internal covering number at scale $r$, that is, $N_s(\tilde u_i,r)=m$ for all $i=1,\ldots,M$.
For each $f(\tilde u_i)$, choose an $r$-cover attaining
$N_s(\tilde u_i,r)$, with centers
$c_{i,1},\ldots,c_{i,m}\in f(\tilde u_i)$. Set
$\mathcal C_i:=\{B_{\mathcal U}(c_{i,\ell},r):1\le \ell\le m\}$ and let
$C_i:=\bigcup_{B\in\mathcal C_i}B$ be the induced $r$-neighborhood.
For stable distinguishability at scale $r$, the $r$-neighborhoods $C_1,\ldots,C_M$ are required to be individually $r$-chain connected and pairwise externally separated in the sense that
\begin{equation}
\label{eq:theorem_4.15_external_separation}
C_i\cup C_j
\text{ is not }r\text{-chain connected},
\qquad i\ne j.
\end{equation}
For each $f(\tilde u_i)$, define $v_i(r):=\mathcal P_{\mathcal U}(C_i,r/2)$ and
$\underline v(r):=\inf_{1\le i\le M}v_i(r)$. Then
\begin{equation}
\label{eq:theorem_4.15_packing_volume}
\sum_{i=1}^{M}
\mathcal P_{\mathcal U}\left(C_i,\frac r2\right)
\le
\mathcal P_{\mathcal U}\left(\mathcal U,\frac r2\right).
\end{equation}
Consequently,
\begin{equation}
\label{eq:theorem_4.15_hamming_bound}
M
\le
\left\lfloor
\frac{
\mathcal P_{\mathcal U}\left(\mathcal U,\frac r2\right)
}{
\underline v(r)
}
\right\rfloor
\le
\left\lfloor
\frac{
\mathcal P_{\mathcal U}\left(\mathcal U,\frac r2\right)
}{m}
\right\rfloor
\le
\left\lfloor
\frac{
N_{\mathcal U}\left(\mathcal U,\frac r2\right)
}{m}
\right\rfloor .
\end{equation}
\end{theorem}

\begin{prof}
\label{prof:4.15}
For each $f(\tilde u_i)$, choose centers $x_{i,1},\ldots,x_{i,v_i(r)}\in C_i$ such that the balls $B_{\mathcal U}(x_{i,\ell},r/2)$ are pairwise disjoint and realize $v_i(r)=\mathcal P_{\mathcal U}(C_i,r/2)$.

We first show that the packing families chosen from different $r$-neighborhoods are mutually disjoint. Each $C_i$ contains $f(\tilde u_i)$ and is $r$-chain connected by the stable distinguishability condition. Therefore, by Corollary~\ref{corollary:4.13}, the external separation condition~\eqref{eq:theorem_4.15_external_separation} directly implies
\begin{equation}
\label{eq:theorem_4.15_dinf}
d_{\inf}(C_i,C_j)>r,
\qquad i\ne j.
\end{equation}
Hence, for any $x\in C_i$ and $y\in C_j$ with $i\ne j$, we have $d_{\mathcal U}(x,y)>r$.

Suppose, for contradiction, that for some $i\ne j$ there exist indices $a,b$ such that
\begin{equation*}
B_{\mathcal U}\left(x_{i,a},\frac r2\right)
\cap
B_{\mathcal U}\left(x_{j,b},\frac r2\right)
\ne\varnothing .
\end{equation*}
Then there exists $z\in B_{\mathcal U}(x_{i,a},r/2)\cap B_{\mathcal U}(x_{j,b},r/2)$.
By the triangle inequality,
\begin{equation*}
d_{\mathcal U}(x_{i,a},x_{j,b})
\le
d_{\mathcal U}(x_{i,a},z)
+
d_{\mathcal U}(z,x_{j,b})
\le r.
\end{equation*}
Since $x_{i,a}\in C_i$ and $x_{j,b}\in C_j$, this contradicts
\eqref{eq:theorem_4.15_dinf}. Therefore, the balls chosen from different $r$-neighborhoods are pairwise disjoint.

By the definition of the packing number of $\mathcal U$, their total number is bounded above by the maximum value $\mathcal P_{\mathcal U}(\mathcal U,r/2)$. Hence
\begin{equation*}
\sum_{i=1}^{M}v_i(r)
=
\sum_{i=1}^{M}
\mathcal P_{\mathcal U}\left(C_i,\frac r2\right)
\le
\mathcal P_{\mathcal U}\left(\mathcal U,\frac r2\right).
\end{equation*}

Since $\underline v(r)=\inf_{1\le i\le M}v_i(r)$, we have
\begin{equation*}
M\underline v(r)
\le
\sum_{i=1}^{M}v_i(r)
\le
\mathcal P_{\mathcal U}\left(\mathcal U,\frac r2\right).
\end{equation*}
Since $M$ is an integer, this gives
\begin{equation*}
M
\le
\left\lfloor
\frac{
\mathcal P_{\mathcal U}\left(\mathcal U,\frac r2\right)
}{
\underline v(r)
}
\right\rfloor ,
\end{equation*}
which gives the first inequality in \eqref{eq:theorem_4.15_hamming_bound}.

By Lemma~\ref{lemma:4.14} applied to $X=f(\tilde u_i)$, for each $i$,
\begin{equation*}
m=N_s(\tilde u_i,r)=N_{\mathcal U}(f(\tilde u_i),r)
\le
\mathcal P_{\mathcal U}\left(f(\tilde u_i),\frac r2\right).
\end{equation*}
Since $f(\tilde u_i)\subseteq C_i$, monotonicity of the packing number gives
$\mathcal P_{\mathcal U}(f(\tilde u_i),r/2)\le\mathcal P_{\mathcal U}(C_i,r/2)=v_i(r)$.
Thus $m\le v_i(r)$ for all $i$, and hence $m\le\underline v(r)$. Consequently,
\begin{equation*}
\left\lfloor
\frac{
\mathcal P_{\mathcal U}\left(\mathcal U,\frac r2\right)
}{
\underline v(r)
}
\right\rfloor
\le
\left\lfloor
\frac{
\mathcal P_{\mathcal U}\left(\mathcal U,\frac r2\right)
}{m}
\right\rfloor .
\end{equation*}
Finally, applying Lemma~\ref{lemma:4.14} to $X=\mathcal U$ gives
$\mathcal P_{\mathcal U}(\mathcal U,r/2)\le N_{\mathcal U}(\mathcal U,r/2)$. Therefore
\begin{equation*}
\left\lfloor
\frac{
\mathcal P_{\mathcal U}\left(\mathcal U,\frac r2\right)
}{m}
\right\rfloor
\le
\left\lfloor
\frac{
N_{\mathcal U}\left(\mathcal U,\frac r2\right)
}{m}
\right\rfloor .
\end{equation*}
Combining the above inequalities proves \eqref{eq:theorem_4.15_hamming_bound}.
\end{prof}

\begin{remark}
\label{remark:4.16}
The bound in Theorem~\ref{theorem:4.15} is not determined by the common internal covering number $m$ alone. The number $m$ gives a uniform covering complexity for each regular synonymous set at scale $r$, but semantic symbols are represented by synonymous sets, and the same internal covering number may correspond to different internal geometric occupations in the syntactic space. The quantity $v_i(r)$ records this additional information by measuring the distinguishable syntactic volume actually occupied by the induced $r$-neighborhood $C_i$. When the covering balls are concentrated and overlap substantially, the effective occupied volume is smaller and the bound becomes looser; when the covering balls are more dispersed and closer to being separated from one another, the effective occupied volume is larger and the bound becomes tighter. Thus, under a common covering-complexity constraint, the set-level distinguishable partition capacity is not a single point quantity, but varies with the internal geometric occupation of synonymous sets.
\end{remark}

\section{Extension to Continuous Syntactic Spaces}
\label{sec:5}

The preceding sections treat the syntactic space as finite. In that setting, the quotient map maps equivalent syntactic symbols to the same semantic symbol, and the distinguishability of the induced fibers is studied through covering and packing numbers. In semantic communication, however, syntactic representations are often continuous-valued, such as feature embeddings, latent representations, or physical signals. It is therefore natural to ask which parts of the finite theory persist when the syntactic alphabet is replaced by a continuous space.

Throughout this section, $\|\cdot\|$ denotes a norm on $\mathbb R^n$, and $\mathcal U\subseteq\mathbb R^n$ is compact and is equipped with the metric $d_{\mathcal U}(u,v):=\|u-v\|$ and the Borel $\sigma$-algebra $\mathcal B(\mathcal U)$. The notation $\lambda^n$ denotes the $n$-dimensional Lebesgue measure on $\mathbb R^n$. Let $U$ be a $\mathcal U$-valued syntactic variable on $(\Omega,\mathcal F,\mathbb P)$. When the distribution of $U$ admits a probability density function $p(u)$ supported on $\mathcal U$, we write
\begin{equation*}
\mathbb P(U\in B)
=\mathbb P\bigl(\{\omega\in\Omega\mid U(\omega)\in B\}\bigr)
=\int_B p(u)\,\mathrm d\lambda^n(u),
\qquad B\in\mathcal B(\mathcal U).
\end{equation*}

Let $\{\mathcal U_{i_s}\}_{i_s=1}^{\tilde N}$ be a finite Borel partition of $\mathcal U$, that is,
\begin{equation*}
\mathcal U=\bigcup_{i_s=1}^{\tilde N}\mathcal U_{i_s},
\qquad
\mathcal U_{i_s}\cap\mathcal U_{j_s}=\varnothing,\quad i_s\neq j_s.
\end{equation*}
We assume that each $\mathcal U_{i_s}$ satisfies $0<\lambda^n(\mathcal U_{i_s})<\infty$. The induced equivalence relation on $\mathcal U$ is then defined by
\begin{equation*}
u\sim v
\quad\Longleftrightarrow\quad
\exists\, i_s\in\{1,\ldots,\tilde N\}\ \text{such that}\ u,v\in\mathcal U_{i_s}.
\end{equation*}
Let $\tilde{\mathcal U}:=\{\tilde u_{i_s}:1\le i_s\le\tilde N\}$ be the associated semantic space, and define $q:\mathcal U\to\tilde{\mathcal U}$ by $q(u)=\tilde u_{i_s}$ for $u\in\mathcal U_{i_s}$. With $f(\tilde u):=q^{-1}(\{\tilde u\})$, we have $f(\tilde u_{i_s})=q^{-1}(\{\tilde u_{i_s}\})=\mathcal U_{i_s}$.

The associated semantic variable is $\tilde U:=q\circ U$.
Hence, for each semantic symbol $\tilde u_{i_s}\in\tilde{\mathcal U}$, its probability is inherited from the syntactic variable through the corresponding fiber:
\begin{equation*}
\mathbb P(\tilde U=\tilde u_{i_s})
=\mathbb P(U\in\mathcal U_{i_s})
=\int_{\mathcal U_{i_s}}p(u)\,\mathrm d\lambda^n(u).
\end{equation*}
Substituting this inherited probability gives the semantic entropy of $\tilde U$ as
\begin{equation}
H_s(\tilde U)
:=
-\sum_{i_s=1}^{\tilde N}
\left(\int_{\mathcal U_{i_s}}p(u)\,\mathrm d\lambda^n(u)\right)
\log
\left(\int_{\mathcal U_{i_s}}p(u)\,\mathrm d\lambda^n(u)\right).
\end{equation}

The expression above is the exact discrete entropy of the quotient-induced semantic distribution. To compare it with the continuous syntactic density, let $V_{i_s}:=\lambda^n(f(\tilde u_{i_s}))=\lambda^n(\mathcal U_{i_s})$ be the volume of the corresponding synonymous set and write its average density as $\bar p_{i_s}:=\mathbb P(\tilde U=\tilde u_{i_s})/V_{i_s}$. Replacing $p$ by these fiber averages leads to the local-volume approximation
\begin{equation}
H_s(\tilde U)
\approx
h(U) -\mathbb E(\log V)
=
-\int_{\mathcal U}p(u)\log p(u)\,\mathrm d\lambda^n(u)
-\mathbb E(\log V),
\end{equation}
where the expectation term is $\mathbb E(\log V)=\sum_{i_s=1}^{\tilde N}\mathbb P(\tilde U=\tilde u_{i_s})\log V_{i_s}.$

The error in this approximation is governed by the difference between $p(u)$ and its fiber average $\bar p_{i_s}$. Proposition~\ref{proposition:5.1} shows that this error is nonnegative, vanishes as the maximal diameter of the partition tends to zero, and has a quadratic bound under the Lipschitz condition.

\begin{proposition}
\label{proposition:5.1}
Keep the notation introduced above. For each Borel partition $\{\mathcal U_{i_s}\}_{i_s=1}^{\tilde N}$, set $V_{i_s}:=\lambda^n(\mathcal U_{i_s})$ and $\rho:=\max_{1\le i_s\le \tilde N}\operatorname{diam}(\mathcal U_{i_s})$. If $p$ is continuous on $\mathcal U$, then along any sequence of such partitions with $\rho\to0$,
\begin{equation*}
H_s(\tilde U)
-
\left[
h(U)
-
\mathbb E(\log V)
\right]
\to0,
\end{equation*}
where $h(U):=-\int_{\mathcal U}p(u)\log p(u)\,\mathrm d\lambda^n(u)$.
Under the stronger conditions that $p$ is $L_p$-Lipschitz with respect to $d_{\mathcal U}$ and $m:=\min_{u\in\mathcal U}p(u)>0$, every such partition satisfies
\begin{equation}
0\le
H_s(\tilde U)
-
\left[
h(U)
-
\mathbb E(\log V)
\right]
\le
\frac{L_p^2}{2m\ln2}\lambda^n(\mathcal U)\rho^2.
\end{equation}
Consequently, as $\rho\to0$ in the Lipschitz case,
\begin{equation*}
H_s(\tilde U)
=
h(U)-\mathbb E(\log V)+O(\rho^2).
\end{equation*}
\end{proposition}

\begin{prof}
Fix a finite Borel partition $\{\mathcal U_{i_s}\}_{i_s=1}^{\tilde N}$. For each fiber $\mathcal U_{i_s}$, denote the average value of $p$ on this fiber by
\begin{equation*}
\bar p_{i_s}:=
\frac{\mathbb P(\tilde U=\tilde u_{i_s})}{V_{i_s}}
=
\frac{1}{V_{i_s}}\int_{\mathcal U_{i_s}}p(u)\,\mathrm d\lambda^n(u).
\end{equation*}
Then
\begin{equation*}
\mathbb P(\tilde U=\tilde u_{i_s})
\log
\frac{\mathbb P(\tilde U=\tilde u_{i_s})}{V_{i_s}}
=
V_{i_s}\bar p_{i_s}\log\bar p_{i_s} 
=
\int_{\mathcal U_{i_s}}
1 \cdot \bar p_{i_s}\log\bar p_{i_s}\,\mathrm d\lambda^n(u).
\end{equation*}
By the definitions of $H_s(\tilde U)$, $h(U)$ and $\mathbb E(\log V)=\sum_{i_s=1}^{\tilde N}\mathbb P(\tilde U=\tilde u_{i_s})\log V_{i_s}$, we have
\begin{equation}
\begin{aligned}
&H_s(\tilde U)
-
\left[
h(U)
-
\sum_{i_s=1}^{\tilde N}
\mathbb P(\tilde U=\tilde u_{i_s})\log V_{i_s}
\right] \\
&=
\int_{\mathcal U}p(u)\log p(u)\,\mathrm d\lambda^n(u)
-
\sum_{i_s=1}^{\tilde N}
\mathbb P(\tilde U=\tilde u_{i_s})
\log
\frac{\mathbb P(\tilde U=\tilde u_{i_s})}{V_{i_s}} \\
&=
\sum_{i_s=1}^{\tilde N}
\int_{\mathcal U_{i_s}}
\left[
p(u)\log p(u)
-
\bar p_{i_s}\log\bar p_{i_s}
\right]
\,\mathrm d\lambda^n(u).
\end{aligned}
\label{eq:proposition_5.1_1}
\end{equation}
Let $\phi(x):=x\log x$ with the convention $\phi(0)=0$. Since $\phi$ is convex, Jensen's inequality gives
\begin{equation*}
\phi\left(
\frac{1}{V_{i_s}}
\int_{\mathcal U_{i_s}}p(u)\,\mathrm d\lambda^n(u)
\right)
\le
\frac{1}{V_{i_s}}
\int_{\mathcal U_{i_s}}\phi(p(u))\,\mathrm d\lambda^n(u).
\end{equation*}
By the definition of $\bar p_{i_s}$, this becomes
\begin{equation*}
\phi(\bar p_{i_s})
\le
\frac{1}{V_{i_s}}
\int_{\mathcal U_{i_s}}\phi(p(u))\,\mathrm d\lambda^n(u).
\end{equation*}
Multiplying both sides by $V_{i_s}$, we obtain
\begin{equation*}
\int_{\mathcal U_{i_s}}\phi(p(u))\,\mathrm d\lambda^n(u)
\ge
V_{i_s}\phi(\bar p_{i_s})
=
\int_{\mathcal U_{i_s}}1\cdot \phi(\bar p_{i_s})\,\mathrm d\lambda^n(u).
\end{equation*}
Therefore, by expanding $\phi(x)=x\log x$,
\begin{align*}
\int_{\mathcal U_{i_s}}
\left[
\phi(p(u))-\phi(\bar p_{i_s})
\right]
\,\mathrm d\lambda^n(u)
&=
\int_{\mathcal U_{i_s}}
\left[
p(u)\log p(u)-\bar p_{i_s}\log\bar p_{i_s}
\right]
\,\mathrm d\lambda^n(u)
\ge0.
\end{align*}

We next prove convergence. Since $\mathcal U$ is compact and $p$ is continuous on $\mathcal U$, $p$ is uniformly continuous and bounded. Hence $\phi$ is uniformly continuous on the compact interval $[0,\|p\|_\infty]$. For any $u\in\mathcal U_{i_s}$, by the definition of $\bar p_{i_s}$,
\begin{align*}
|p(u)-\bar p_{i_s}|
&=
\left|
\frac{1}{V_{i_s}}
\int_{\mathcal U_{i_s}}
\bigl(p(u)-p(v)\bigr)\,\mathrm d\lambda^n(v)
\right| \le
\frac{1}{V_{i_s}}
\int_{\mathcal U_{i_s}}
|p(u)-p(v)|\,\mathrm d\lambda^n(v) \\
&\le
\frac{1}{V_{i_s}}
\int_{\mathcal U_{i_s}}
\sup_{w\in\mathcal U_{i_s}}|p(u)-p(w)|\,\mathrm d\lambda^n(v) =
\sup_{w\in\mathcal U_{i_s}}|p(u)-p(w)|.
\end{align*}
Therefore, as $\rho\to0$, the quantity $|p(u)-\bar p_{i_s}|$ tends to zero uniformly over all fibers. By the uniform continuity of $\phi$, it follows that
\begin{equation*}
\sup_{1\le i_s\le\tilde N}\sup_{u\in\mathcal U_{i_s}}
\left|
\phi(p(u))-\phi(\bar p_{i_s})
\right|
\to0.
\end{equation*}
Using $a\le |a|$ together with $\phi(x)=x\log x$ in \eqref{eq:proposition_5.1_1} gives
\begin{align*}
0
&\le
H_s(\tilde U)
-
\left[
h(U)
-
\mathbb E(\log V)
\right] \le
\sum_{i_s=1}^{\tilde N}
\int_{\mathcal U_{i_s}}
\left|
\phi(p(u))-\phi(\bar p_{i_s})
\right|
\,\mathrm d\lambda^n(u) \\
&\le
\sum_{i_s=1}^{\tilde N}
V_{i_s}
\sup_{u\in\mathcal U_{i_s}}
\left|
\phi(p(u))-\phi(\bar p_{i_s})
\right| \le
\left(\sum_{i_s=1}^{\tilde N}V_{i_s}\right)
\sup_{1\le i_s\le\tilde N}\sup_{u\in\mathcal U_{i_s}}
\left|
\phi(p(u))-\phi(\bar p_{i_s})
\right| \\
&=
\lambda^n(\mathcal U)
\sup_{1\le i_s\le\tilde N}\sup_{u\in\mathcal U_{i_s}}
\left|
\phi(p(u))-\phi(\bar p_{i_s})
\right|
\to0.
\end{align*}

It remains to prove the quadratic estimate under the Lipschitz condition. Since $p$ is supported on the compact set $\mathcal U$ and is positive on $\mathcal U$, compactness gives $m:=\min_{u\in\mathcal U}p(u)>0$.
For each $u\in\mathcal U_{i_s}$, Taylor's formula at $\bar p_{i_s}$ gives
\begin{equation*}
\phi(p(u))
=
\phi(\bar p_{i_s})
+
\phi'(\bar p_{i_s})(p(u)-\bar p_{i_s})
+
\frac12\phi''(\xi_u)(p(u)-\bar p_{i_s})^2,
\end{equation*}
where $\xi_u$ lies between $p(u)$ and $\bar p_{i_s}$. Since $p(u)\ge m$ and $\bar p_{i_s}\ge m$, we have $\phi''(\xi_u)=\frac{1}{\xi_u\ln2}\le\frac{1}{m\ln2}$. Moreover, $\int_{\mathcal U_{i_s}}(p(u)-\bar p_{i_s})\,\mathrm d\lambda^n(u)=0$.
Integrating the Taylor expansion over $\mathcal U_{i_s}$, the first-order term vanishes and hence
\begin{equation*}
\int_{\mathcal U_{i_s}}
\left[
\phi(p(u))-\phi(\bar p_{i_s})
\right]
\,\mathrm d\lambda^n(u)
\le
\frac{1}{2m\ln2}
\int_{\mathcal U_{i_s}}
(p(u)-\bar p_{i_s})^2
\,\mathrm d\lambda^n(u).
\end{equation*}
By the Lipschitz condition, for any $u\in\mathcal U_{i_s}$,
\begin{align*}
|p(u)-\bar p_{i_s}|
&=
\left|
\frac{1}{V_{i_s}}
\int_{\mathcal U_{i_s}}
(p(u)-p(v))\,\mathrm d\lambda^n(v)
\right| \le
\frac{1}{V_{i_s}}
\int_{\mathcal U_{i_s}}
|p(u)-p(v)|\,\mathrm d\lambda^n(v) \\
&\le
\frac{1}{V_{i_s}}
\int_{\mathcal U_{i_s}}
L_p d_{\mathcal U}(u,v)\,\mathrm d\lambda^n(v) \le
L_p\operatorname{diam}(\mathcal U_{i_s})
\le
L_p\rho.
\end{align*}
Thus,
\begin{equation*}
\int_{\mathcal U_{i_s}}
(p(u)-\bar p_{i_s})^2
\,\mathrm d\lambda^n(u)
\le
L_p^2\rho^2V_{i_s}.
\end{equation*}
Summing over all $i_s$ yields
\begin{align*}
0
&\le
H_s(\tilde U)
-
\left[
h(U)
-
\sum_{i_s=1}^{\tilde N}
\mathbb P(\tilde U=\tilde u_{i_s})\log V_{i_s}
\right] \le
\frac{L_p^2}{2m\ln2}
\rho^2
\sum_{i_s=1}^{\tilde N}V_{i_s}.
\end{align*}
Since $\{\mathcal U_{i_s}\}_{i_s=1}^{\tilde N}$ is a partition of $\mathcal U$, we have $\sum_{i_s=1}^{\tilde N}V_{i_s}=\lambda^n(\mathcal U)$.
Therefore,
\begin{equation*}
0\le
H_s(\tilde U)
-
\left[
h(U)
-
\mathbb E(\log V)
\right]
\le
\frac{L_p^2}{2m\ln2}\lambda^n(\mathcal U)\rho^2.
\end{equation*}
This proves both the convergence and the quadratic estimate.
\end{prof}

After a finite Borel partition and the quotient map, each continuous fiber is abstracted into a semantic symbol. The resulting first-order semantic space is therefore finite and discrete. Higher-order semantic variables are then built from these discrete semantic symbols, not from the pointwise structure of the original syntactic space. Consequently, the structural results of Section~\ref{sec:3} extend to the present setting without changing their proofs.

For the geometric discussion below, we retain the definitions of syntactic balls and internal covering numbers from Section~\ref{sec:2}, together with the $L$-Lipschitz evaluation function $\mathcal T$ and its associated set-level notion $\tilde{\mathcal T}$ from Section~\ref{sec:4}.

The main modification concerns the $r$-chain connectedness condition introduced in Section~\ref{sec:4}. In the finite discrete syntactic space, every nonempty connected subset is a singleton, so connectivity was formulated at scale $r$ through $r$-chain connectedness. In the continuous setting, we instead impose convexity on regular fibers, which guarantees ordinary connectedness and provides a natural geometric regularity condition for higher-dimensional syntactic spaces.

\begin{definition}
\label{definition:5.2}
In the continuous setting, a semantic symbol $\tilde u\in\tilde{\mathcal U}$ is called $\varepsilon$-regular if its fiber $f(\tilde u)$ is $\varepsilon$-evaluation stable and convex. When no confusion can arise, $f(\tilde u)$ is called a continuous regular synonymous set.
\end{definition}

\begin{proposition}
\label{proposition:5.3}
Let $\tilde u\in\tilde{\mathcal U}$ be a semantic symbol whose fiber $f(\tilde u)$ is convex. For $r>0$, let $\mathcal C:=\{B_{\mathcal U}(c_i,r)\}_{i=1}^{N_s(\tilde u,r)}$ be an internal $r$-cover of $f(\tilde u)$ attaining $N_s(\tilde u,r)$, and set $S_i:=f(\tilde u)\cap B_{\mathcal U}(c_i,r)$. Define the associated intersection graph $\mathcal G_{\mathcal C}$ by taking the balls in $\mathcal C$ as vertices and joining two distinct vertices $B_{\mathcal U}(c_i,r)$ and $B_{\mathcal U}(c_j,r)$ whenever $S_i\cap S_j\neq\varnothing$.
Then $\mathcal G_{\mathcal C}$ is connected. Denoting its diameter with respect to shortest-path distance by $D(\mathcal G_{\mathcal C})$, the intra-fiber evaluation range satisfies
\begin{equation}
\Delta\tilde{\mathcal T}(f(\tilde u))
\le
L\operatorname{diam}(f(\tilde u))
\le
2Lr\bigl(D(\mathcal G_{\mathcal C})+1\bigr)
\le
2LrN_s(\tilde u,r).
\end{equation}
Consequently, $\tilde u$ is $\varepsilon$-regular whenever $\varepsilon\ge 2LrN_s(\tilde u,r)$. For the fixed cover $\mathcal C$, it suffices to require $\varepsilon\ge 2Lr\bigl(D(\mathcal G_{\mathcal C})+1\bigr)$.
\end{proposition}

\begin{prof}
The argument follows Proposition~\ref{proposition:4.12}, with the graph adjacency modified to reflect ordinary connectedness. Since $f(\tilde u)$ is convex, it is connected. The sets $S_i$ form a finite relatively closed cover of $f(\tilde u)$, and hence their intersection graph $\mathcal G_{\mathcal C}$ is connected.

If two vertices indexed by $i$ and $j$ are adjacent, choose $z\in S_i\cap S_j$. Then
\begin{equation*}
d_{\mathcal U}(c_i,c_j)
\le
d_{\mathcal U}(c_i,z)+d_{\mathcal U}(z,c_j)
\le 2r.
\end{equation*}
Thus, for arbitrary $u,v\in f(\tilde u)$, following a shortest path between covering balls containing $u$ and $v$ gives
\begin{equation*}
d_{\mathcal U}(u,v)
\le
r+2rD(\mathcal G_{\mathcal C})+r
=
2r\bigl(D(\mathcal G_{\mathcal C})+1\bigr).
\end{equation*}
Since $\mathcal G_{\mathcal C}$ has $N_s(\tilde u,r)$ vertices, $D(\mathcal G_{\mathcal C})\le N_s(\tilde u,r)-1$.
Taking the supremum over $u,v\in f(\tilde u)$ in the Lipschitz inequality gives $\Delta\tilde{\mathcal T}(f(\tilde u))\le L\operatorname{diam}(f(\tilde u))$. Combining this with the preceding bounds proves the asserted inequalities. Since $f(\tilde u)$ is convex, either stated condition on $\varepsilon$ implies that $\tilde u$ is $\varepsilon$-regular.
\end{prof}

\begin{remark}
\label{remark:5.4}
Unlike the local geometric estimate in Proposition~\ref{proposition:5.3}, a nontrivial global counterpart of Theorem~\ref{theorem:4.15} does not follow from the present continuous assumptions alone. In the finite metric setting of Section~\ref{sec:4}, no canonical geometric volume is available, so covering and packing numbers jointly quantify the space occupied by synonymous sets at a prescribed resolution. In the present continuous setting, Lebesgue measure provides a direct notion of volume. If the fibers form an equal-volume partition of $\mathcal U$, with $\lambda^n(f(\tilde u_i))=V$ for all $i=1,\ldots,M$, then measure additivity gives
\begin{equation*}
\lambda^n(\mathcal U)
=
\sum_{i=1}^{M}\lambda^n(f(\tilde u_i))
=
MV,
\end{equation*}
which is merely an identity of measures. Any further upper bound on $M$ requires an additional operational resolution or separation constraint. In a digital communication architecture, such a constraint is introduced by a finite-resolution quantizer $Q:\mathcal U\to\mathcal U_Q$. Once $Q$ is fixed, the induced discrete syntactic alphabet $\mathcal U_Q$ falls within the discrete framework of Section~\ref{sec:4}, where Theorem~\ref{theorem:4.15} provides the relevant bounds under its stated conditions.
\end{remark}

\section{Conclusion}
\label{sec:6}

Within the framework of semantic information theory, we formulate synonymity on the syntactic space as an equivalence relation. The induced quotient maps and quotient spaces provide formal definitions of synonymous mappings, synonymous sets, and semantic variables, with each semantic variable taking values in its corresponding quotient space. On this basis, we develop a higher-order analysis of semantic variables along two complementary directions: depth extension and breadth extension. Depth extension describes the hierarchical abstraction and information aggregation induced by successive quotient maps, whereas breadth extension describes evaluation stability within synonymous sets and distinguishability between distinct synonymous sets at a fixed semantic level. We further extend this quotient formulation to continuous syntactic spaces, so that the discrete and continuous settings can be expressed within a common quotient-induced structure, while their probabilistic and geometric analyses depend on the underlying measure, metric, and operational resolution. Future work may investigate how to learn equivalence relations and the corresponding quotient maps from data and task objectives while accounting for layered structure, evaluation stability within synonymous sets, and distinguishability between them, with applications to multilevel semantic representations, hierarchical semantic coding, and task-adaptive semantic communication.

\paragraph{Conflict of Interest} The authors declare no conflict of interest.
\bibliographystyle{plain}
\bibliography{refs}
\end{document}